\documentclass[twocolumn, preprint2]{aastex702}

\usepackage{silence}
\usepackage{amsmath}
\usepackage{url}
\usepackage[T1]{fontenc}
\usepackage{caption}
\usepackage{upgreek}
\usepackage{chemformula}

\setchemformula{arrow-offset=1pt,arrow-min-length=0pt}

\pdfoutput=1

\received{October 9, 2026}

\revised{November 18, 2026; Revised December 1, 2026}

\accepted{December 3, 2026}

\submitjournal{ApJ}

\shorttitle{JWST: Spatial-Spectral Evolution of D-PAHs}

\shortauthors{Boersma~et~al.}

\graphicspath{{./}{figures/}}

\defcitealias{2023ApJ...959...74B}{Paper~I}

\begin{document}

\title{JWST: Deuterated PAHs, PAH-nitriles, and PAH Overtone and Combination Bands \textit{II: Deuterated- and Cyano-PAHs Along the Low-mass Stellar Life Cycle}}

\correspondingauthor{C.~Boersma}

\author[0000-0002-4836-217X]{C.~Boersma}
\affiliation{NASA Ames Research Center, MS 245-6, Moffett Field, CA 94035-1000, USA}
\email[show]{Christiaan.Boersma@nasa.gov}

\author[0000-0002-6049-4079]{L.J.~Allamandola}
\affiliation{NASA Ames Research Center, MS 245-6, Moffett Field, CA 94035-1000, USA}
\affiliation{Bay Area Environmental Research Institute, P.O. Box 25 Moffett Field, CA 94035-0001}
\email{allamandola@sbcglobal.net}

\author[0000-0001-6035-3869]{V.J.~Esposito}
\affiliation{Schmid College of Science and Technology, Chapman University, Orange, CA 92866, USA}
\email{vesposito@chapman.edu}

\author[0000-0002-1440-5362]{J.D.~Bregman}
\affiliation{NASA Ames Research Center, MS 245-6, Moffett Field, CA 94035-1000, USA}
\affiliation{Bay Area Environmental Research Institute, P.O. Box 25 Moffett Field, CA 94035-0001}
\email{jdb849@gmail.com}

\author[0000-0003-4716-8225]{R.C.~Fortenberry}
\affiliation{Department of Chemistry \& Biochemistry, University of Mississippi, MS 38677-1848, USA}
\email{r410@olemiss.edu}

\author[0000-0003-2552-3871]{A.~Maragkoudakis}
\affiliation{NASA Ames Research Center, MS 245-6, Moffett Field, CA 94035-1000, USA}
\affiliation{Bay Area Environmental Research Institute, P.O. Box 25 Moffett Field, CA 94035-0001}
\email{Alexandros.Maragkoudakis@nasa.gov}

\author[0000-0002-8341-342X]{P.~Temi}
\affiliation{NASA Ames Research Center, MS 245-6, Moffett Field, CA 94035-1000, USA}
\email{Pasquale.Temi@nasa.gov}

\author[0000-0002-2598-2237]{T.J.~Lee}
\altaffiliation{Deceased}
\affiliation{NASA Ames Research Center, MS 245-6, Moffett Field, CA 94035-1000, USA}
\email{Timothy.J.Lee@nasa.gov}

\author[0000-0002-2541-1602]{E.~Peeters}
\affiliation{Department of Physics and Astronomy \& The Institute for Earth and Space Exploration, The University of Western Ontario, London, ON N6A 3K7, Canada}
\email{epeeters@uwo.ca}

\begin{abstract}

This is the second paper studying the NIRSpec-IFU $\sim$1--5.3~\textmu m observations from James Webb Space Telescope program 1591 that targets seven objects along the low-mass stellar life cycle. Here, the focus is on the 4.1--5.1~\textmu m region and emission signatures from deuterated (D) and cyano (CN) PAHs. Spectra are extracted using a circular ($r$=1\textquotedbl.5) aperture as well as from spatial zones identified through cluster analysis. Employing detailed modeling, the observations are decomposed into different spectral components. Any signature of the aromatic D-PAH feature at the canonical 4.40~\textmu m position is negligible with [D/H]\textsubscript{aro} $<$ 1\%. The presence of aliphatic D-PAH bands at 4.65 and 4.75~\textmu m is inconsistent, with one appearing without the other and the prominence of one over the other varying. [D/H]\textsubscript{ali} ranges from 1.2--25.2\% for the circular extractions. The spectral-spatial analysis reaches its limits due to significant drops in signal-to-noise. Nonetheless, qualitatively the results mirror those from the single extractions. Anharmonic PAH absorption spectra are computed using density-functional-theory. They corroborate earlier suggestions that the aromatic D-PAH band is broader and offset from the canonical position. The revised band is congruent with the observed 4.35~\textmu m `PAH bump' in most targets. Interpreting the bump as such results in [D/H]\textsubscript{aro} $\simeq$ 1.2--6.2\%. The recently revised 4.5~\textmu m position for the \ch{C+N} stretch and band profile in CN-PAHs matches a distinct, strong feature in NGC~7027. Interpreting the feature as such yields a CN-PAH/PAH fraction $\sim$10\%, which is significant, but can be reconciled by the elevated levels of CN present.

\end{abstract}


\section{Introduction}
\label{sec:introduction}

The James Webb Space Telescope's \citep[JWST;][]{2023PASP..135f8001G} combination of unprecedented spatial-spectral coverage and unsurpassed sensitivity allow long-standing astronomical questions to be addressed. One such question is whether the `missing' cosmic deuterium (D) is hiding in D-substituted PAHs \citep[D-PAHs; see e.g.,][]{2021ApJ...917L..35A, 2025ApJ...984L..42D}.

While high-redshift [D/H] measurements are consistent with Big Bang predictions \citep[e.g.,][ and references therein]{2021JCAP...03..046Y} and values found in the interstellar medium (ISM) can reach those consistent with astration \citep[e.g.,][]{2006ApJ...647.1106L}, considerable spatial variability in the ratio has been observed \citep[e.g.,][]{1999ApJ...520..182J, 2023ApJ...946...34F}.

Polycyclic aromatic hydrocarbons (PAHs) have been proposed as a possible sink for D, thereby accounting for the observed variations. Since D is slightly more strongly bonded to the parent PAH than hydrogen, peripheral H is preferentially exchanged with D, leading to enrichment over time \citep[][]{2020A&A...635A...9W}. The level of enrichment is dependent on object type and local astrophysical and astrochemical conditions \citep[e.g.,][]{2000ApJ...538..691S, 2004ApJ...604..252P, 2014ApJ...780..114O, 2016A&A...586A..65D, 2018arXiv180305731K, 2024A&A...685A..74P, 2025A&A...694A.174F, 2025ApJ...983..136Y}.

Spurred on by the detection of PAHs with cyano (CN; nitriles) substitutions in the radio \citep[CN-PAHs;][]{2018Sci...359..202M, 2021Sci...371.1265M, 2024A&A...690L..13C, 2026A&A...705L...7C}, the search for their counterpart IR signatures has begun. Their IR detection has the potential to provide important insight into the ongoing nitrogen chemistry between and across a large variety of astronomical objects. Even so, the IR characterization of CN-PAHs will likely not be as straightforward as their detection in the radio. The near-IR signatures of CN- and D-PAHs are predicted to fall in the same wavelength region, with the possibility of band confusion \citep[e.g.,][]{1997ApJ...476..932B, 2021ApJ...917L..35A, 2024MNRAS.531L..87E, 2025ApJ...984L..42D}.

JWST General Observer (GO) Cycle~1 program 1591 set out, among other goals, to study the level of D- and CN-PAH substitution between and across different extended objects along the low-mass stellar life cycle \citep[][]{2023PASP..135c8001B}. Program 1591 is described in \citeauthor{2023ApJ...959...74B} (\citeyear{2023ApJ...959...74B}; \citetalias{2023ApJ...959...74B} hereafter) and provides a broad, first look analysis that focuses on full aperture extracted spectra. Building on that work, a careful spectral-spatial analysis of potential spectral signatures from D- and CN-PAHs is made herein. Any retrieved signatures are put in context and characterized using existing as well as newly-computed, high-accuracy, anharmonic density-functional-theory (DFT) computations \citep[see e.g.,][]{2023MolPhy2261570E, 2026NatComm.........E}. Hence, sufficient reference data are now available for such an analysis and to provide the necessary insights to distinguish and quantify CN- and D-PAH IR observations.

This paper is organized as follows. Section~\ref{sec:observations} briefly describes the observations and data reduction. Section~\ref{sec:analysis} sets out the different analysis techniques employed. Section~\ref{sec:results} presents and discusses the results, putting them in context of DFT-computed anharmonic reference spectra. In Section~\ref{sec:implications} astrophysical implications are drawn. Lastly, Section~\ref{sec:conclusions} provides a summary with conclusions.

\section{Observations and Data Reduction}
\label{sec:observations}

Seven well-studied objects along the low-mass stellar life cycle with strong PAH emission were observed using the NIRSpec instrument in its IFU configuration \citep[][]{2022A&A...661A..82B}. These objects span two H~\textsc{ii}-regions, two reflection nebulae (RNe), two proto-planetary nebulae (PPNe), and two planetary nebulae (PNe) for a total of eight observations. Table~\ref{tab:observations} lists the observations with center coordinates and object type. Instrument parameters and a brief description of each target with imaging showing the IFU footprints can be found in \citetalias{2023ApJ...959...74B}.

\begin{deluxetable}{lccr}
  \tablecaption{Observations\label{tab:observations}} \tablehead{
  \colhead{target} & \colhead{ra (ICRS)} & \colhead{dec (ICRS)} & \colhead{type}\\
  \colhead{} & [h m s] & [d m s] & \colhead{}
  }
  \startdata
      M17-PDR            & 18 20 23.26 & -16 12 31.28 & H~\textsc{ii} \\
      M17-B-PDR          & 18 20 24.35 & -16 11 52.96 & H~\textsc{ii} \\
      NGC1333-SVS3       & 03 29 10.40 & +31 21 51.12 & RN            \\
      NGC2023-PDR        & 05 41 41.00 & -02 15 41.70 & RN            \\
      IRAS21282+5050-RIM & 21 29 58.69 & +51 04 01.89 & PPN           \\
      IRAS21282+5050-BKG & 21 29 57.99 & +51 03 50.92 & BKG           \\
      HD44179-SPIKE      & 06 19 57.98 & -10 38 07.22 & PPN           \\
      BD+303639-RIM      & 19 34 45.28 & +30 30 52.72 & PN            \\
      NGC7027-EDGE       & 21 07 01.50 & +42 14 20.79 & PN            \\
  \enddata
\end{deluxetable}

The data reduction largely follows that described in \citetalias{2023ApJ...959...74B}\footnote{The STScI-processed data may be obtained from the MAST archive at \dataset[https://doi.org/10.17909/x16g-g718]{https://doi.org/10.17909/x16g-g718}.}, with deviations briefly described below.

To take full advantage of some of the latest advancements, the development version of the JWST Calibration Pipeline at \texttt{2.1.0.dev26+gbc97034a5} was used with CRDS context \texttt{jwst\_1537.pmap} running under the high-performance Intel$^{\text{\textregistered}}$ Distribution for Python (3.12.8). This allowed enabling 1/f-noise removal, compensating for the picture frame effect from small thermal instabilities, and using the Simple Improved Reference Subtraction (SIRS) method to correct for detector drifts in the \texttt{Detector1Pipeline} stage. In \texttt{Spec3Pipeline} the \texttt{OutlierDetection} step was enabled.

\section{Analysis}
\label{sec:analysis}

Before turning to the spectral-spatial analysis, first single circular ($r$=1\textquotedbl.5, center coordinates in Table~\ref{tab:observations}), full aperture extracted spectra for each object are considered to gauge the overall data analysis approach. This provides added insight as \citetalias{2023ApJ...959...74B} focused predominantly on M17-B-PDR alone.

Since earlier laboratory and DFT computations have put the aromatic \ch{C-D} stretch at 4.40~\textmu m, its aliphatic counterpart near 4.65~\textmu m, and the CN stretch around 4.5~\textmu m, the spectral range under consideration is limited to 4.1--5.1~\textmu m \citep[see e.g.,][and references therein]{2021ApJ...917L..35A, 2024A&A...685A..74P}. This encompasses all three bands, providing sufficient bandwidth to identify and distinguish their signal from other spectral features. These `canonical' positions coincide with those used in the analysis in \citetalias{2023ApJ...959...74B} and will be revisited later in Section~\ref{subsec:anharmonic}.

\subsection{Full Aperture}
\label{subsec:full}

\begin{figure}
    \centering
    \includegraphics[width=0.90\linewidth]{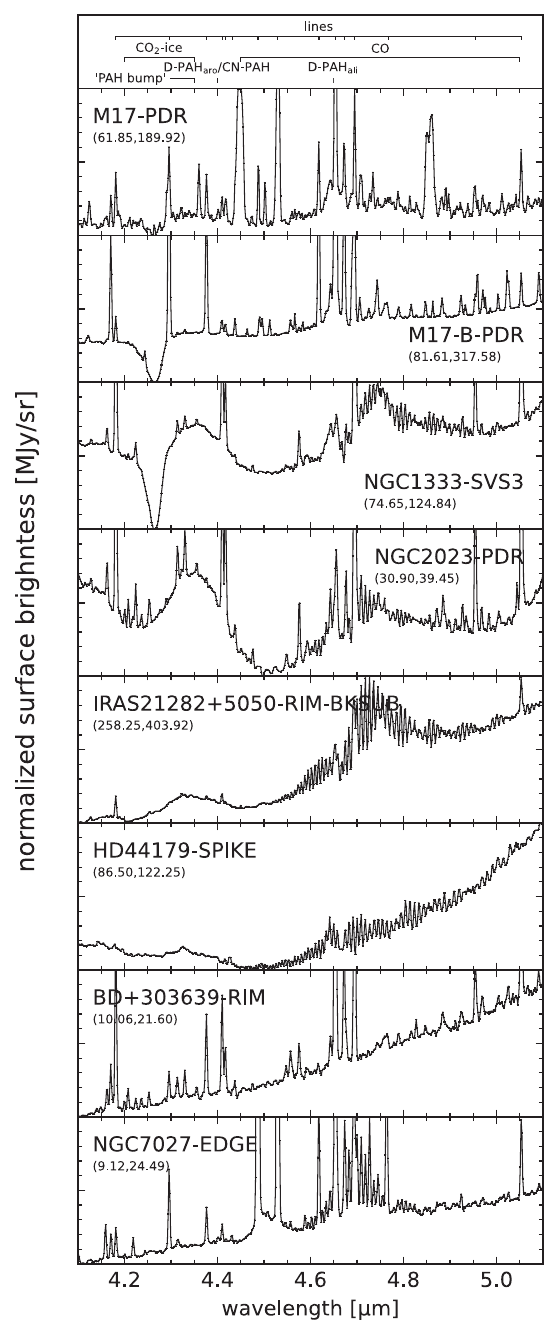}
    \caption{Full circular ($r$=1\textquotedbl.5) aperture extracted 4.1--5.1~\textmu m spectrum for each of the eight targets. Error bars have been indicated, but are typically smaller than the perceived line thickness. Positions and ranges of prominent spectral components are indicated in the top panel. The surface brightness (in MJy/sr) at the lower and upper end of each panel are given below the target name in parentheses.}
    \label{fig:stack}
\end{figure}

The 4.1--5.1 \textmu m spectrum of each target is shown in Figure~\ref{fig:stack}. Each panel is framing the spectrum such that the minimum surface brightness in the spectral window is at zero and the maximum, ignoring any strong emission lines, is at one. The top panel identifies a number of spectral components, including a plethora of narrow atomic/molecular emission lines, absorption from CO\textsubscript{2}-ice, the molecular ro-vibrational emission structure from CO, the PAH bump, and possibly signatures from D- and CN-PAHs \citepalias[see also][]{2023ApJ...959...74B}.

In mathematical form, the spectrum can be approximated as:
\begin{align}
    F_{\nu}(\lambda) = &\ e^{-[\tau_{\nu,\text{dust}}(\lambda) + \tau_{\nu,\text{ice}}(\lambda)]}\ \times \label{eq:components} \\
    & \big[ F_{\nu,\text{cont}}(\lambda) + F_{\nu,\text{D-PAH}}(\lambda) \notag \\
    & + F_{\nu,\text{lines}}(\lambda) + F_{\nu,\text{ro-vib}}(\lambda)\big] \notag\ ,
\end{align}
\noindent where $F_{\nu,\text{cont}}(\lambda)$ is made up of two components, namely a broadband continuum, represented here by a 3\textsuperscript{rd}-order Bernstein polynomial \citep[$B_{3}(\lambda)$;][]{1912CSMK...13....1B}, and a broad `PAH bump' nominally centered at $\sim$4.35~\textmu m that is representative of one of the features attributed to the PAH-continuum in this region \citepalias[][]{2023ApJ...959...74B}. The Bernstein polynomial employs strictly positive coefficients to ensure a positive curve and the PAH bump is described by a Gaussian profile ($G_{\rm bump}({\lambda})$). For NGC7027-EDGE the bump is shifted to match a unique, prominent feature at 4.5~\textmu m. $F_{\nu,\text{D-PAH}}(\lambda)$ is the emission ascribed to D-PAHs and is described by three Gaussian profiles. One is representative of aromatic D-PAHs, and the other two are for their aliphatic moieties, canonically centered at $\sim$4.40, $\sim$4.65, and $\sim$4.75~\textmu m, respectively. $F_{\nu,\text{lines}}(\lambda)$ describes the many simple atomic and molecular emission lines, which are each being represented with a Gaussian profile. More complex emission lines are captured by the $F_{\nu,\text{ro-vib}}(\lambda)$ term. Here, this includes those originating from CO and \textsuperscript{13}CO, with the former capturing lines up to $v_{\rm max}{=}5$ and the latter $v_{\rm max}{=}1$. For both isotopes $J_{\rm max}{=}30$ and their excitation temperatures have been tied (see Appendix~\ref{app:CO} for details). $\tau_{\nu,\text{dust}}(\lambda) + \tau_{\nu,\text{ice}}(\lambda)$ captures the attenuation, which is made up of extinction by dust along the line of sight, modeled using the curve from \citet{2023ApJ...950...86G} for $R_{V}$=5.5 that is representative of `dusty' media, and absorption by ices. Here, CO$_{2}$-ice is considered, where the absorption data for H\textsubscript{2}O+CO\textsubscript{2} (10:1) ice at 10~K from \citet{1999A&A...350..240E} obtained from the Leiden Ice Database \citep[][]{2022A&A...668A..63R} is used.

\begin{figure}
    \centering
    \includegraphics[width=0.90\linewidth]{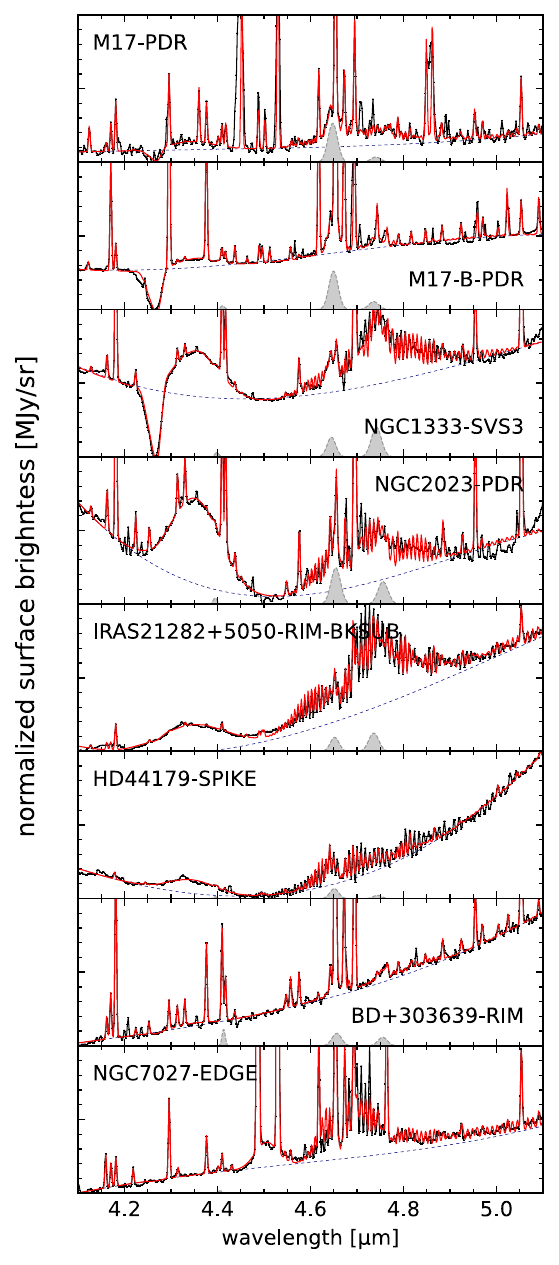}
    \caption{Full circular ($r$=1\textquotedbl.5) aperture extracted 4.1--5.1~\textmu m spectrum for each of the eight targets (black) fitted using a multi-component spectral model (red). The dashed line (blue) shows the extinction corrected broadband continuum. Error bars have been indicated, but are typically smaller than the perceived line thickness. The grey shaded Gaussian profiles below the spectra indicate the retrieved canonical aromatic and aliphatic Gaussian D-PAH components. See Section~\ref{subsec:full} for details. \label{fig:stack_fit}}
\end{figure}

Equation~\eqref{eq:components} is implemented in Python as a multi-component model using \texttt{astropy}'s modeling framework with appropriate boundary conditions set. Subsequently, the observations are fitted, where the spectra have been normalized to increase numerical stability during fitting and propagated uncertainties are taken into account. Figure~\ref{fig:stack_fit} summarizes the results of the fits; Appendix~\ref{app:fitting} provides the details of the analysis for each target. Visualizations of the fits are shown in Figure~\ref{app:fig:fitting}, properties of PAH-like components are given in Table~\ref{tab:gaussian_like}, and those of the extinction, CO, and CO\textsubscript{2} are listed in Table~\ref{tab:fit}.

Identifying every single line is beyond the scope of this paper. The spectral decomposition only seeks to provide the necessary accuracy to establish the presence of D-PAH emission, which, as shown below, is largely in line with earlier studies. Considering this, the model performs well.

\subsection{Spatial}
\label{subsec:spatial}

With the eight targets being spatially extended and the NIRSpec-IFU positioned such that it covers rims, spikes, edges, and other regions of interest, considerable spectral variation is present across each field-of-view (FOV). To study these variations, a tradeoff is sought between spatial and spectral fidelity, ensuring a sufficient signal-to-noise ratio (SNR) without the loss of significant spatial information. To that end, first the edges of the FOV are clipped by two spaxels and the data cube re-binned in the spatial domain by 2$\times$2 elements while linearly interpolating any missing data. Second, a clustering technique is used to identify and combine spectra into spectrally alike zones.

Machine Learning (ML) offers advanced techniques to organize complex data and have been successfully employed in IR astronomy \citep[e.g.,][]{2014ApJ...795..110B, 2016ApJ...832...51B, 2018ApJ...858...67B,2019ApJ...887...46B, 2024A&A...685A..77P, 2024ApJ...975..177B}. Here, Bisecting K-means Clustering is used, as it is unsupervised, fast, relatively straightforward to reason about, and has a proven track record \citep[e.g.,][]{2018ApJ...858...67B}. Advantage is taken of the large selection of ML-algorithms readily available through the \texttt{scikit-learn} Python library.

The two main considerations in k-means clustering are the number of bins ($k$) and the type of normalization employed, if any. Regarding the former, the optimum number of bins is established employing the so-called elbow-method. Here, a distortion score is computed, which is the sum-of-squared errors (SSE) and tends to decrease as the number of clusters increases. When plotting the distortion score versus $k$ and the graph looks like an ``arm'', the location of the ``elbow'' represents the optimum value of $k$. Essentially, this is the point where adding more bins yields a diminishing return in explaining the observed SSE. To visualize the elbow-method and establish the optimum number of bins the Python package \texttt{yellowbrick} is used.

\begin{figure*}
    \centering
    \includegraphics[width=\linewidth]{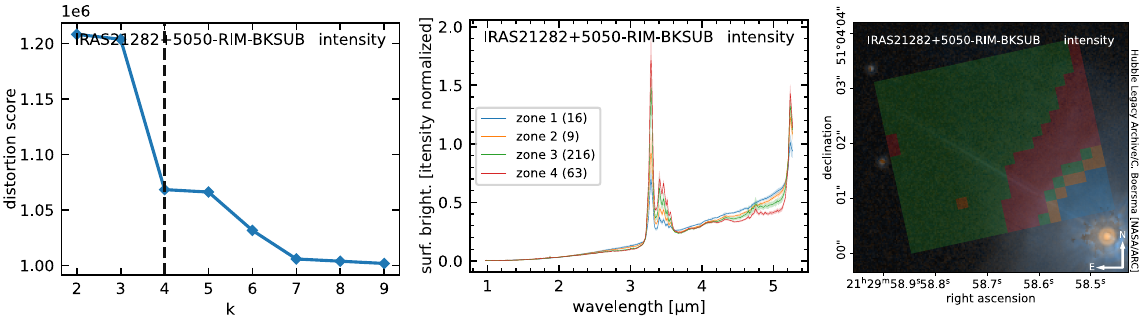}
    \caption{Results from performing Bisecting K-means Clustering on the IRAS21282+5050-RIM-BKSUB observations. Left: Distortion score versus number of bins ($k$), depicting the characteristic ``arm'' and optimal number of clusters at the ``elbow''. Middle: Average spectrum and the associated standard deviation for each of the identified cluster zones. In the legend, in parenthesis, the number of spaxels in each bin is given. Right: Shell-like spatial organization of the identified cluster zones mirror the underlying HST image. Each cluster zone's color matches that of its spectrum in the middle panel. See Section~\ref{sec:analysis} for details.}
    \label{fig:elbow}
\end{figure*}

The many simple emission lines dominating the clustering analysis are removed using \texttt{pybaselines}' \texttt{arpls} algorithm (\texttt{lam}=1e-8, \texttt{tol}=1e-8), taking propagated uncertainties into account. The $\sim$1--5.3~\textmu m data are then preprocessed by removing the mean and scaling to unit variance to promote numerical stability. When the data is not normalized, the spectra are simply organized by total intensity. An effective approach has proven to be normalization by total integrated intensity, which results in the clustering organizing by spectral shape \citep[e.g.,][]{2018ApJ...858...67B}. Figure~\ref{fig:elbow} demonstrates the results when applying this approach to the IRAS21282+5050-RIM-BKSUB observations. The left panel of the figure reveals that the optimum value for $k$ is four. In the middle panel the average spectrum and its standard deviation for each of the identified cluster zones is shown. Lastly, in the right panel the shell-like spatial organization of the zones is revealed, which mirrors that observed in the underlying Hubble Space Telescope (HST) image. The red zone appears more extended and embedded in the green zone. The clustering maps for each of the targets can be found in Figure~\ref{fig:clustering_maps}.

\begin{figure}
    \centering
    \includegraphics[width=\linewidth]{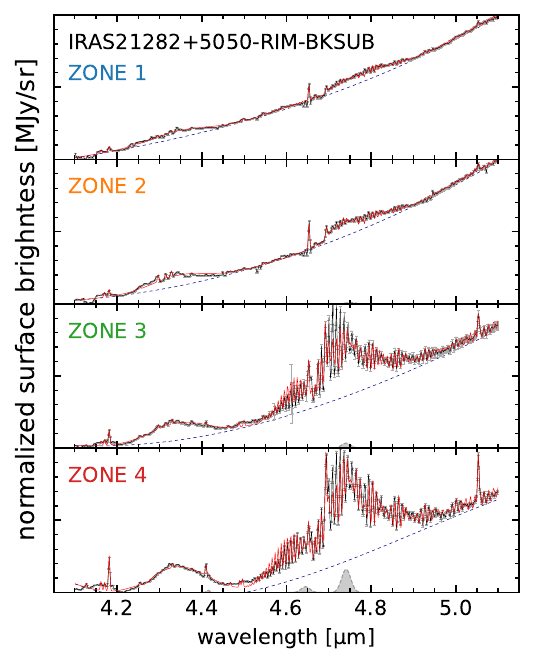}
    \caption{The 4.1--5.1~\textmu m spectrum for each of the four zones identified through K-means Clustering for IRAS21282+5050-RIM-BKSUB (black) fitted using a multi-component spectral model (red). The dashed line (blue) shows the extinction corrected broadband continuum. Error bars have been indicated, but can be smaller than the perceived line thickness. The grey shaded Gaussian profiles below the spectra indicate the retrieved canonical aromatic and aliphatic Gaussian D-PAH components. See Section~\ref{subsec:spatial} for details.\label{fig:clustering_model}}
\end{figure}

For each target, the zone information for the clusters is saved to disk and used to generate averaged spectra that include the emission lines. Subsequently, their 4.1--5.1~\textmu m spectra are decomposed in the same manner as described in Section~\ref{subsec:full} for the full-aperture extracted spectra. Figure~\ref{fig:clustering_model} presents the spectral decomposition results for each of the four zones identified for IRAS21282+5050-RIM-BKSUB. The spectral decomposition of each target's zones can be found in Figure~\ref{fig:clustering_fits}.

\section{Results and Discussion}
\label{sec:results}

From inspecting the 4.1--5.1~\textmu m spectrum for each of the eight targets in Figure~\ref{fig:stack}, straightforward identification of any D/CN-PAH signature is significantly complicated by the complexity of the spectral region. Thus, even with NIRSpec particular care must be taken to isolate any potential D/CN-PAH emission from other spectral components. Therefore, to establish any true detections requires careful and detailed spectral decomposition along the lines of earlier work  (e.g., \citealt{2016A&A...586A..65D, 2022ApJ...941..190O}; \citetalias{2023ApJ...959...74B}; \citealt{2025ApJ...984L..42D}).

\subsection{Single Aperture}
\label{sec:single}

Figure~\ref{fig:stack_fit} shows that each of the full-aperture extracted spectra are readily reproduced using the model described in Section~\ref{subsec:full}, with a typical 3--8\% mismatch in total surface brightness, computed as the integrated surface brightness of the observation divided by the integral over the absolute residual ($\sigma_{\rm fit}$; see Appendix~\ref{app:fitting}). A mismatch well below 10\% is good given the overall complexity of the spectra. Nonetheless, some difficulties are apparent and touched on in Appendix~\ref{app:fitting}.

Table~\ref{tab:ratios} presents the full-aperture-derived degree of deuteration [D/H] after following the approach used in \citetalias{2023ApJ...959...74B} that is based on \citet{2020ApJS..251...12Y}. However and in contrast to \citetalias{2023ApJ...959...74B}, corrections for extinction and absorption by H\textsubscript{2}O+CO\textsubscript{2}-ice have been applied. In addition, the 3.3 and 3.4~\textmu m band strengths (Table~\ref{tab:pah_features}) used in the 4.40/3.3 and 4.65/3.4 ratios are now determined using the decomposition components from \cite{2025A&A...701A.111V}, which far better describe the substructure of the observed emission.

\begin{deluxetable}{lDDDD}
\tablecaption{De-reddened Band Ratios and Derived Deuterated Fractions \label{tab:ratios}}
\tablehead{
  \colhead{target} & \twocolhead{I$_{\rm 4.40}$/I$_{\rm 3.3}$} & \twocolhead{[D/H]$_{\rm aro}$} & \twocolhead{I$_{\rm 4.65}$/I$_{\rm 3.4}$} & \twocolhead{[D/H]$_{\rm ali}$}\\
  \colhead{} & \twocolhead{[$\times$10\textsuperscript{-4}]} & \twocolhead{[\%]} & \twocolhead{[$\times$10\textsuperscript{-2}]} & \twocolhead{[\%]}
}
\decimals
\startdata
M17-PDR & - & - & 9.4(0.8) & 10.5(5.0) \\
M17-B-PDR & 17.8(0.3) & 0.22(0.12) & 27.0(0.6) & 25.2(9.9) \\
NGC1333-SVS3 & 2.0(0.1) & 0.02(0.01) & 1.5(0.09) & 1.8(0.9) \\
NGC2023-PDR & 1.6(0.1) & 0.02(0.01) & 1.4(0.07) & 1.7(0.9) \\
IRAS21282+5050-RIM-BKSUB & - & - & 1.0(0.06) & 1.2(0.6) \\
HD44179-SPIKE & 2.2(0.7) & 0.03(0.02) & 2.8(0.9) & 3.3(2.0) \\
BD+303639-RIM & 34.5(29.4) & 0.43(0.43) & 6.1(5.0) & 7.1(6.4) \\
NGC7027-EDGE & 4.6(1.0) & 0.06(0.03) & - & - \\
\enddata
\tablecomments{Uncertainties are given in parenthesis. Those on the deuterated fractions are predominantly driven by variations in the ratio of integrated cross sections and the blackbody intensity ratio. See Section~\ref{sec:single} for details.}
\end{deluxetable}

Based on the canonical 4.40~\textmu m position for the aromatic CD stretch, [D/H]\textsubscript{aro} is negligible at $<$1\% in all cases (Table~\ref{tab:ratios}). Obtained from the 4.65~\textmu m aliphatic D-PAH feature alone, [D/H]\textsubscript{ali} ranges from $\sim$1.2--25.2\% in all targets. Of particular note, the uncertainties on the deuterated fractions are predominantly driven by variations in the ratio of integrated cross sections and the blackbody intensity ratio used in the determination \citep[][]{2020ApJS..251...12Y}. That is, the SNR for the D-PAH features ranges from $\sim$3--94 for all but BD+3036390-RIM, which has a SNR $\simeq$ 1.2 (see Table~\ref{tab:gaussian_like}). The spectral decomposition for each of the full-aperture extracted spectra is discussed in detail in Appendix~\ref{app:fitting}.

\subsection{Spatial}
\label{subsec:extended}

The clustering maps for the eight targets can be found in Figure~\ref{fig:clustering_maps} and the decomposition of the spectrum associated with each identified zone in Figure~\ref{fig:clustering_fits}. Tables~\ref{tab:clustering_pah_properties} and \ref{tab:clustering_non-pah_properties} present the PAH-like components and those for the extinction, CO, and CO\textsubscript{2} derived for each zone, respectively.

Figure~\ref{fig:clustering_fits} reveals that most of the 4.1--5.1~\textmu m spectra do not show much variation when moving from zone-to-zone. This is perhaps not that surprising when recalling that the clustering is performed on the entire $\sim$1--5.3~\textmu m spectra. Nonetheless, even when considering the \emph{full} spectra, the variation between zones can be small, especially when it concerns targets like M17, NGC1333, and NGC2023 that do not have a distinct spatial feature like an edge, spike, or rim falling in the FOV.

Only in two cases, i.e., NGC2023-PDR zone 1 and NGC7027-EDGE zone 1, the spectrum appears oddly noise-dominated and unreliable. On occasion, emission lines appear and disappear from zone-to-zone, some of which are entirely suppressed in the full-aperture extracted spectra. Though, overall the decomposition performs well when compared to the full-aperture extractions in terms of $\sigma_{\rm fit}$, despite fewer spaxels contributing to each spectrum, lowering the SNR. Nonetheless, while the spectra are now spatially less convoluted, the tradeoff between spatial information and SNR results in significant uncertainties in the parameters derived from the spectral decomposition.

The considerable correlation between many of the parameters to begin with is now even stronger and the lowered SNR is unable to break it. Therefore, at face value, the clustering-derived results should be considered more qualitative than quantitative based on the parameter values alone. Though, the behavior of the full-aperture extractions, which have a sufficient SNR for a quantitative interpretation, mirror those found for the zones and therefore offers confidence in the general interpretation of the results. The results of the spatial-spectral decomposition for each of the targets is discussed in detail in Appendix~\ref{app:ML}.

\subsection{Computed Anharmonic Deuterated-PAH Reference Spectra}
\label{subsec:anharmonic}

\begin{figure}
  \centering
  \includegraphics[width=0.8\linewidth]{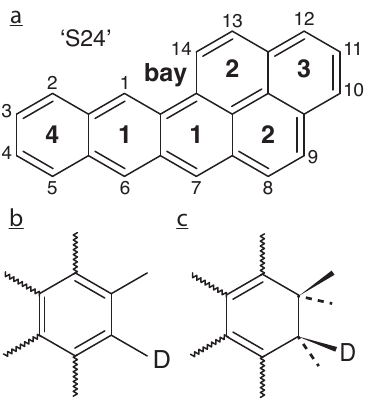}
  \caption{The chemical structure of the base S24 PAH  (C\textsubscript{24}H\textsubscript{14}) showing the deuterium substitution sites (a), increasing counter-clock-wise, and the hydrogen adjacency class of each ring as well as its bay region. (b) Depiction of an aromatic and (c) aliphatic \ch{C-D} bond.}
  \label{fig:base}
\end{figure}

To better understand the PAH \ch{C-D} stretches, anharmonic DFT \emph{absorption} spectra are computed for different, deuterated forms of the `S24' PAH (C\textsubscript{24}H\textsubscript{14}), whose chemical structure is shown in Figure~\ref{fig:base}a. This particular PAH is chosen as its size does not impose significant computational challenges while it possesses all the different hydrogen adjacency classes, i.e., solo (1), duo (2), trio (3), and quartet (4) hydrogens, as well as bay-region hydrogen atoms. This same molecule has been previously examined by \citet{2004ApJ...614..770H} in the context of PAH deuteration using harmonic DFT and on its own recently by \citet{2026ApJ...1009.113W} using semi-empirical, anharmonic quantum chemical methods.

The peak position of a \ch{C-H} or even \ch{C-D} stretch depends on its `local' molecular environment and hydrogen adjacency class. For example, the symmetric stretching vibrations of the hydrogens flanking the bay region are hindered by the proximity of the hydrogens to each other, resulting in a slight blue shift compared to unhindered stretches. Conversely, the antisymmetric stretch is slightly red shifted \citep[e.g.,][]{2012MNRAS.426..389C}. The same will hold for any D-substituted sites.

Deuterium can directly bond to a PAH in two different ways. First, D can \emph{substitute} for a hydrogen on an \emph{aromatic carbon}, i.e., those that share in the delocalized aromatic bonding across the entire molecule (see Figure~\ref{fig:base}b). Second, D can \emph{add} to a hydrogen atom leaving both D and H bonded to the same, now \emph{aliphatic}, carbon atom \citep[see Figure~\ref{fig:base}c; e.g.,][]{2004ApJ...604..252P}. Besides directly attaching to the PAH itself, D atoms can also be found in aliphatic side groups, such as methyl (-CH\textsubscript{3}) or ethyl (-C\textsubscript{2}H\textsubscript{6}) groups, which themselves are attached to a PAH (PAH-CH\textsubscript{2}D and PAH-C\textsubscript{2}H\textsubscript{5}D), further increasing the D population of the larger PAH molecular class.

\paragraph{The Computations}Anharmonic DFT spectra are computed for a total of 69 different deuterated and non-deuterated versions of the S24 PAH:
\begin{itemize}
    \item the neutral, base, non-deuterated S24;
    \item the cation, base, non-deuterated S24;
    \item 12 singly-deuterated neutral isomers of S24 (C\textsubscript{24}H\textsubscript{13}D; D-PAH\textsubscript{aro}), 12 unique aromatic sites\footnote{Computations for two out of a total of 14 distinctive sites failed.};
    \item neutral S24 with aliphatic character created by hydrogen additions at 12 unique sites (C\textsubscript{24}H\textsubscript{16});
    \item 41 aliphatic sites with single D additions (C\textsubscript{24}H\textsubscript{13}D; D-PAH\textsubscript{ali});
    \item base S24 with a methyl group added at position 14 (C\textsubscript{24}H\textsubscript{13}-CH\textsubscript{3}; methyl); and
    \item S24 with a singly-deuterated methyl group at position 14 (C\textsubscript{24}H\textsubscript{13}-CH\textsubscript{2}D; D-methyl).
\end{itemize}

The computations of optimized geometries, harmonic frequencies, and anharmonic frequencies based on quadratic, cubic, and quartic normal coordinate force constants \citep{Fortenberry22} are performed with the B3LYP \citep[][]{1993JChPh..98.5648B} density functional in conjunction with the N07D basis set \citep[][]{2008CPL...454..139B, 2010PCCP...12.1092B} using \textsc{Gaussian16} \citep[][]{Gaussian16}. The N07D basis set extends the 6-31G(d) basis by adding additional functions derived to improve anharmonic frequency predictions for PAHs \citep[][]{2014PCCP...16.1759B}.

\begin{figure}
  \includegraphics[width=\linewidth]{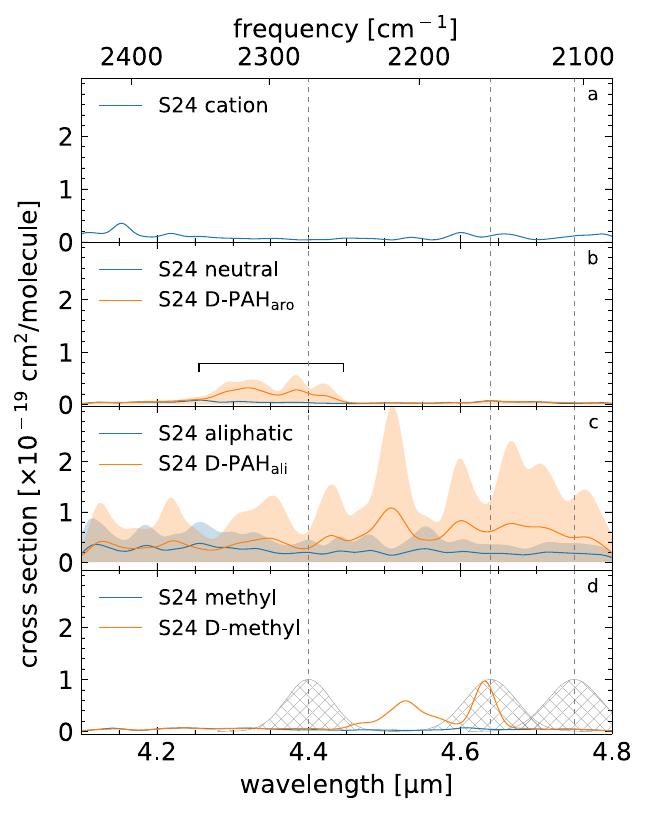}
  \caption{The 4.1--4.8~\textmu m anharmonic spectra of the different flavors of the S24 base PAH. The spectra have been averaged (solid lines) and organized by charge and substitution type. Gaussian line shapes with a FWHM of 15~cm\textsuperscript{\textminus1} are used to convolve each transition. Envelopes show the 1-$\sigma$ standard deviation around the average. The grey, dashed vertical lines indicate the canonical positions of aromatic (4.40~\textmu m) and aliphatic (4.65 and 4.75~\textmu m) \ch{C-D} stretches. Their corresponding Gaussian line profiles are shown in panel d (grey hatched) with a width that corresponds to that of the astronomical 3.3~\textmu m \ch{C-H} stretch feature \citep[FWHM = 36.7~cm\textsuperscript{\textminus1};][]{2004ApJ...611..928V}. See Section~\ref{subsec:anharmonic} for details. \label{fig:anharm}}
\end{figure}

Figure~\ref{fig:anharm} summarizes the anharmonic results by averaging the absorption spectra across the different D substitution sites by substitution type, i.e., aromatic (D-PAH\textsubscript{aro}), aliphatic (D-PAH\textsubscript{ali}), and methyl (D-methyl). Gaussian line profiles with a full-width-at-half-maximum (FWHM) of 15~cm\textsuperscript{\textminus1} ($\sim$0.03~\textmu m) are used to broaden each transition. The figure shows that, on its own in panel a, the S24 cation has bands around 4.65~\textmu m that could contribute to the astronomical feature, albeit intrinsically weakly. Similar structure near 4.65~\textmu m is seen for the neutral and singly substituted neutral aromatic D-PAHs in panel b, which is extremely weak, especially when compared to the stronger, broader feature centered around 4.35~\textmu m. In the case of aliphatic D-PAHs, the spectra in panel c reveal broad structure across the entire 4.1--4.8~\textmu m region, with the strongest features extending from about 4.45--4.8~\textmu m and centered around 4.65~\textmu m. The higher intensity across the spectrum arises from the number of D-PAH\textsubscript{ali} isomers, not necessarily from a large intrinsic IR intensity. Nonetheless, the variation is considerable across the entire wavelength range. Further inspection reveals that this spread depends on the relative positions of the two sp\textsuperscript{3} carbon atoms. Of the 41 singly deuterated sp\textsuperscript{3} isomers, the two sp\textsuperscript{3} carbon atoms were adjacent for 21 isomers and separated for 20 isomers. The majority of adjacent sp\textsuperscript{3} carbons show one or two distinct, strong bands between 4.4--4.8~\textmu m and none between 4.1--4.45~\textmu m. Many of the doublets peak near 4.65 and 4.75~\textmu m. Peaks shift across the region and depend on the positions of the adjacent sp\textsuperscript{3} sites. The majority (17/20) of the spectra from aliphatic D-PAHs with separated sp\textsuperscript{3} sites show many features and are spread across the entire 4.1--4.8~\textmu m region, producing the collective spectrum shown in panel c. Lastly, the spectrum of the deuterated methyl aliphatic side group, as shown in panel d, produces a broad feature with two strong sub-components, one of which falls near 4.65~\textmu m.

In summary, the D-PAH\textsubscript{aro} stretches fall roughly between 4.27--4.44~\textmu m (2252--2270~cm\textsuperscript{\textminus1}), depending on H (or equivalent D) adjacency class and molecular structure; the D-PAH\textsubscript{ali} \ch{C-D} stretches span a different, broader range with the stronger features falling between 4.46--4.8~\textmu m (2242--2080~cm\textsuperscript{\textminus1}), again with some dependence on H adjacency class and for isomers with adjacent sp\textsuperscript{3} carbons only 1 or 2 distinct bands around the canonical positions; and the D-methyl \ch{C-D} stretches produce a broad feature falling between 4.45--4.67~\textmu m (2141--2247~cm\textsuperscript{\textminus1}).

\paragraph{The Updated Position of the Aromatic \ch{C-D} Stretch}The slightly shifted band positions due to H adjacency class, combined with overtone and combination bands from lower lying fundamentals, blend together to produce the broad, structured D-PAH\textsubscript{aro} feature seen in  Figure~\ref{fig:anharm}b. \emph{This feature, which is centered at 4.35~\textmu m, and spans the 4.27--4.44~\textmu m region is blue shifted by $\sim$0.06~\textmu m from the canonical 4.40~\textmu m position and is much broader}.

Although small, this significantly impacts the search for the D-PAH\textsubscript{aro} signatures in space. As illustrated by the corresponding hashed Gaussian profile in Figure~\ref{fig:anharm}d, the canonical PAH\textsubscript{aro} position, used in the analysis of the observations (Section~\ref{sec:analysis}, Figure~\ref{fig:stack_fit}), can only partially accommodate the structure seen in Figure~\ref{fig:anharm}b.

\begin{figure*}
    \centering
    \includegraphics[width=\textwidth]{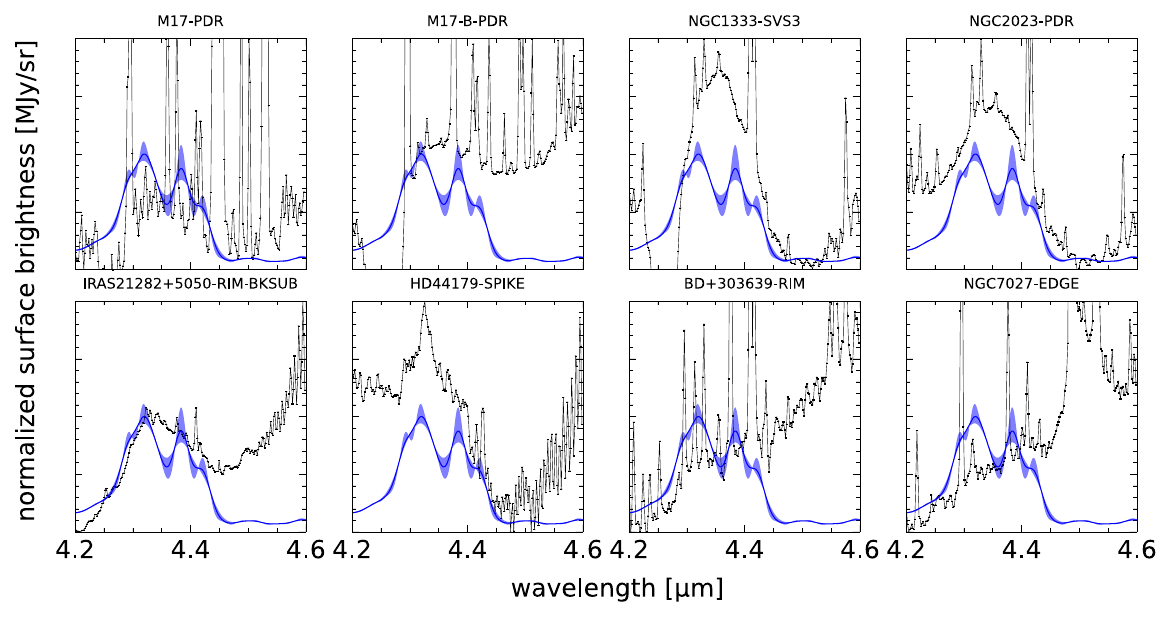}
    \caption{Zoomed-in view of the 4.2--4.6~\textmu m region of the full-aperture JWST spectra for each of the eight targets (black) overlain with the D-PAH\textsubscript{aro} spectrum shown in Figure~\ref{fig:anharm}b (blue line; FWHM = 15~cm\textsuperscript{\textminus1}). The blue envelope shows the variation when considering a FWHM of 10 and 20~cm\textsuperscript{\textminus1}. See Section~\ref{subsec:anharmonic} for details.}
    \label{fig:zoom}
\end{figure*}

Figure~\ref{fig:zoom} zooms in on the 4.2--4.6~\textmu m D-PAH\textsubscript{aro} region for the full-aperture extracted spectra of Figure~\ref{fig:stack} and overlays the average D-PAH\textsubscript{aro} spectrum from Figure~\ref{fig:anharm}b as well as shows the variation when considering a FWHM of 10 and 20~cm\textsuperscript{\textminus1} for each individual transition that makes up the composite profile. The figure shows that the computed spectrum squarely coincides with the observed 4.35~\textmu m emission bump. As a whole, the close agreement of the band center and width of the computed spectrum with that of the observations is remarkable. For HD44179-SPIKE, IRAS21282+5050-RIM-BKSUB, and NGC2023-PDR, the onset, breadth, and subsequent falloff of the computed spectrum almost follows the bump one-to-one. Keeping in mind that the computed average profile is only for the single PAH, S24, it represents all the different H-adjacency classes as well as the majority of possible PAH edge structures. Additionally, as the spectra of larger and larger PAHs with different relative numbers of these sites are considered, the width of the feature will remain roughly the same, and the dip at about 4.35~\textmu m is likely to fill in.

If one then assumes that the entire 4.35~\textmu m bump is produced by the aromatic \ch{C-D} stretch, the [D/H]\textsubscript{aro} significantly increases over the canonical-derived value. This is shown in Table~\ref{tab:d_from_bump}, where the fraction now ranges from $\sim$1.3--6\%, with the bulk of the targets falling between 3--4\%. Note that the table shows no value for NGC7027-EDGE due to it not having a 4.35~\textmu m bump assigned. \citet{2025ApJ...983..136Y}, assuming the 4.35~\textmu m bump in the Orion Bar is associated solely with D-PAH\textsubscript{aro}, derived an upper-limit of [D/H]\textsubscript{aro} $\simeq$ 14\%.

\begin{deluxetable}{lD}
\tablecaption{4.35~\textmu m PAH-bump Derived Aromatic Deuterated Fractions \label{tab:d_from_bump}}
\tablehead{
  \colhead{target} & \twocolhead{[D/H]$_{\rm aro}$} \\
  \colhead{} & \twocolhead{[\%]}
}
\decimals
\startdata
M17-PDR & 3.2(1.7) \\
M17-B-PDR & 6.2(3.1) \\
NGC1333-SVS3 & 3.4(1.7) \\
NGC2023-PDR & 3.5(1.8) \\
IRAS21282+5050-RIM-BKSUB & 4.8(2.4) \\
HD44179-SPIKE & 3.3(2.0) \\
BD+303639-RIM & 1.2(1.3) \\
NGC7027-EDGE\textsuperscript{\dag} & - \\
\enddata
\tablenotetext{\dag}{Not calculated.}
\tablecomments{Uncertainties are given in parenthesis and are predominantly driven by variations in the ratio of integrated cross sections and the blackbody intensity ratio. See also Section~\ref{sec:single}.}
\end{deluxetable}

\section{Astronomical Implications}
\label{sec:implications}

Thanks to JWST's pioneering spatial-spectral capabilities, near- and mid-IR PAH emission spectra are now routinely used to address long standing astrophysical and astrochemical questions. Among these is the question of how much, if any, D is sequestered in PAHs. This has far reaching implications for cosmology, astrochemistry, and the evolution of interstellar matter \citep[e.g.,][and references therein]{2000ApJ...538..691S, 2004ApJ...604..252P, 2006ApJ...647.1106L, 1999ApJ...520..182J, 2014ApJ...780..114O, 2016A&A...586A..65D, 2018arXiv180305731K, 2021ApJ...917L..35A, 2023ApJ...946...34F, 2024A&A...685A..74P, 2025A&A...694A.174F, 2025ApJ...983..136Y}. Similarly for nitrogen in the form of cyano-PAHs (CN-PAHs), the presence or absence of CN-PAH IR emission is of profound importance in elucidating PAH composition, formation, erosion, and evolution (e.g., \citealt{2021ApJ...917L..35A};  \citetalias{2023ApJ...959...74B}). Since N containing aromatic hydrocarbons are common biomolecules, interstellar PAHs incorporating N have been hypothesized to be significant in origin-of-life scenarios \citep[e.g.,][]{1999A&A...350..240E}.

Thus far, the D-PAH\textsubscript{ali} feature around 4.65~\textmu m has readily been detected (\citealt{2011EAS....46..399B, 2004ApJ...604..252P, 2016A&A...586A..65D}; \citetalias{2023ApJ...959...74B}; \citealt{2024A&A...685A..74P, 2025ApJ...984L..42D}). In contrast, detection of a distinct D-PAH\textsubscript{aro} feature around the canonical 4.40~\textmu m position has proven far more elusive (e.g., \citealt{2004ApJ...604..252P, 2022ApJ...941..190O}; \citetalias{2023ApJ...959...74B}; \citealt{2025ApJ...984L..42D, 2025ApJ...983..136Y}). If the astronomical 4.65 ~\textmu m feature is indeed associated with aliphatic \ch{C-D} stretches, this one-sidedness is very odd as it stands in sharp contrast with the observed dominance of emission associated with the aromatic \ch{C-H} stretch at 3.3~\textmu m over the aliphatic \ch{C-H} stretch at 3.4~\textmu m.

While the updated position of the D-PAH\textsubscript{aro} stretch to 4.35~\textmu m computed herein, by \citet[][]{2026NatComm.........E} and suggested by \citet{2025ApJ...983..136Y}, and \citet{2024A&A...685A..74P} goes a long way in resolving this conundrum, it also raises questions about what other features might fall in the largely unexplored 4.2--4.6~\textmu m region. Besides molecular structure and H adjacency class influencing peak positions and profiles, overtone and combination bands from lower lying fundamentals near 8.6~\textmu m are likely to contribute as well \citep[][]{2021ApJ...917L..35A}.

Blending the \ch{C-D} emission with that from the \ch{C+N} stretching band in CN-PAHs has also been considered. Several narrow spectral segments assigned to this band that fall between 4.34--5.0~\textmu m have been reported in the literature (\citealt{2021ApJ...917L..35A}, 4.46--5.0~\textmu m; \citetalias{2023ApJ...959...74B}, 4.34--4.39~\textmu m; \citealt{2024MNRAS.531L..87E}, 4.35--4.4~\textmu m; \citealt{arxiv.2607.20015}, 4.35--4.42~\textmu m). These ranges have been based on anharmonic and scaled harmonic computations using \emph{non-}benchmarked DFT methods. Recent gas-phase IR absorption laboratory experiments coupled with accurate \emph{anharmonic} computations for neutral cyanocoronene and 9-cyanoanthracene revise the \ch{C+N} stretching band. The cyano-PAH stretching band falls in the narrower, and red shifted 4.45--4.56~\textmu m (2192--2247~cm\textsuperscript{\textminus1}) range and is centered at $\sim$4.5~\textmu m \citep[][]{2026NatComm.........E}. Judging from the 0.17~\textmu m width for the \ch{C-D} stretch when considering all D isomers of the S24 PAH, there should be minimal, if any, overlap between the \ch{C-D} and \ch{C+N} stretching regions \citep[][]{2026NatComm.........E}.

\begin{figure}
    \centering
    \includegraphics[width=0.65\linewidth]{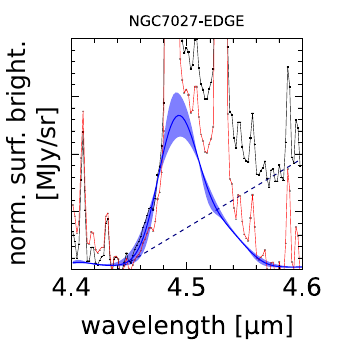}
    \caption{Zoomed-in view of the 4.4--4.6~\textmu m region of the full-aperture JWST spectrum of NGC7027-EDGE (grey). A local baseline (dashed line) subtracted version is also shown (red). Overlain is the CN-PAH spectrum from \citeauthor{2026NatComm.........E} (\citeyear{2026NatComm.........E}; blue line; FWHM = 15~cm\textsuperscript{\textminus1}). The blue envelope shows the variation when considering a FWHM of 10 and 20~cm\textsuperscript{\textminus1}. See Section~\ref{sec:implications} for details.}
    \label{fig:cnzoom}
\end{figure}

As reported by \citet{2026A&A......L....B}, there is a prominent bump centered at 4.5~\textmu m that coincides with the revised position for the \ch{C+N} stretch in the NIRSpec spectrum of NGC7027-EDGE. Figure~\ref{fig:cnzoom} shows an expanded view of the 4.4--4.6~\textmu m region and overlays the CN-PAH spectrum from \citeauthor{2026NatComm.........E} (\citeyear{2026NatComm.........E}; Figure~4) atop that of NGC7027-EDGE. Once a straight baseline representing the local rise in the continuum (dashed line) is removed, the similarity, including the asymmetry, is striking. When interpreting the 4.5~\textmu m bump as originating from the \ch{C+N} stretch in PAHs, the CN-PAH fraction can be determined. Following \citet{2026NatComm.........E} with an intrinsic \ch{C+N}/\ch{C-H} ratio of $\sim$0.34 at 10~eV, the average photon energy absorbed by a PAH in a 198,100~K radiation field, and I\textsubscript{bump}/I\textsubscript{3.3} = 0.035, a CN-PAH fraction of CN-PAH/PAH $\simeq$ 10\% is produced. This unexpectedly large fraction might be reconciled by the proximity of the NIRSpec FOV to a region with an elevated CN abundance \citep[][]{2000ApJ...532..994H, 2010ApJ...722..273H} and the reaction \ch{CN + PAH -> CN-PAH + H} being barrier-less \citep[][]{2009JCP..114.1749T}, therefore occurring easily and promoting efficient substitution.

The updated positions for the D- and CN-PAH stretches provide another example of the need for accurate reference data to support reliable interpretation of JWST spectra. The now clear separation and improved accuracy of the PAH \ch{C-D} and \ch{C+N} stretching features resolve the odd D-PAH\textsubscript{aro}/D-PAH\textsubscript{ali} ratios and CD-CN feature blending ambiguities. In light of these updates, the distribution of D- and CN-PAHs along the low-mass stellar life cycle as discussed in \citet{2021ApJ...917L..35A} and \citet{2023ApJ...959...74B} can be reexamined.\\

The standard picture assumes that PAHs are formed in carbon-rich stellar envelopes (CSE) as PAHs shine brightly in PPNe and PNe. These objects are expected to be poor in D as it is consumed, not produced, in stars \citep[][]{2006ApJ...647.1106L}. However, CN-PAHs are likely to be present since the necessary building blocks are abundant and co-spatial with PAH forming regions \citep[][]{2000A&AS..142..181C, 2001ApJ...546L.123C, 2008ApJ...673..445F, 2017A&A...601A...4A}. These building blocks are considered key intermediates in PAH formation and destruction reactions \citep[][]{Hamid_2014, 2015ARPC...66...43K, Parker_2017, 2020ApJ...895...97S}. Thus, a mixture of pure PAHs, CN-PAHs, and PAHs containing heterocyclic N should be part of the ejecta from CSEs and PN that reach the interstellar medium (ISM). If this picture is correct, emission from PNe and PPNe should show evidence for CN-PAHs, but no D-PAH emission. After passing through the PN and into the diffuse ISM, the nascent PAH population is subjected to millions of years of UV irradiation, particle bombardment, shocks, and reactions with H and D as well as with simple interstellar compounds. Here, aromatic D-enrichment via H exchange is predicted to take place \citep[][]{1989ApJS...71..733A, 2000ApJ...538..691S, 2020A&A...635A...9W}, side groups like CN are eliminated, and the emission is dominated by D-PAHs. As molecular clouds form, densities increase, and PAH processing at that point includes reactions with dust and ices.\\

Considering the updated D-PAH\textsubscript{aro} position and its assignment to the PAH `4.35~\textmu m bump' (see Figure~\ref{fig:zoom} and Table~\ref{tab:d_from_bump}), there is strong evidence for D-PAH\textsubscript{aro} in most objects along the low-mass stellar life cycle. On the one hand, this is inconsistent with the largely anti-correlated evolutionary behavior expected for D- and CN-PAHs suggested by \citet{2021ApJ...917L..35A} and \citetalias{2023ApJ...959...74B}. However, on the other hand, the PN NGC7027-EDGE does appear to show anti-correlated behavior as its spectrum reveals a very strong, new feature that squarely falls at the revised CN-PAH position (4.5~\textmu m; \citealt{2026NatComm.........E}) along with no discernible 4.35~\textmu m bump. Clearly, this deserves more attention with a larger sample of different targets along the low-mass stellar life cycle.

In revisiting Figure~\ref{fig:stack}, a very small feature can be tentatively identified at 4.5~\textmu m for the PPNe HD44179-SPIKE and IRAS2182+5050-RIM-BKSUB, but the intensity of this feature in these objects is small compared to that seen in NGC7027-EDGE. The only other PN in the sample is BD+303639-RIM, and it shows no sign of emission at 4.5~\textmu m. Nonetheless, the presence of a D-PAH\textsubscript{aro} signature in these objects refutes the simple picture and raises important questions about what is observed along the LOS and how D astration efficiency might vary from object-to-object.

Such questions can only be answered with additional observations of these and similar objects and exploring how the intensities of these D- and CN-PAH features depend on distance from the exciting stars. Moreover, while searching for unique D- and CN-PAH signatures in the 4--5~\textmu m region is the first step, one IR band does not necessarily make a firm assignment. Confirmation requires the detection and subsequent correlation with corresponding mid-IR signatures.

Advantageously, as with pure PAHs, D- and CN-PAHs have far richer spectra in the mid-IR than in the near-IR. While there is significant overlap between some of these features and the familiar, strong mid-IR PAH bands, there are several regions with minimal or no overlap \citep[][]{2025MNRAS.538.3130B}. When considering such, IFU-like observations, it is important, as demonstrated here, to ensure a sufficient SNR to allow for a reliable spatial-spectral analysis of the generally weak features.

The current observations push the spatial information contained in the NIRSpec-IFU observations to their limits. Only the spatial evolution for IRAS21282+5050-RIM-BKSUB can be somewhat straightforward and qualitatively reasoned about. That is, at face value, the 4.35~\textmu m bump becomes more-and-more pronounced when moving further away from the center of the nebula. While tempting to associate this behavior with an increase in PAH deuteration when moving from the exposed central region through the different shells into the diffuse ISM, this is most certainly a contrast effect since [D/H]\textsubscript{aro} as determined from the bump, though very uncertain, is actually the hightest closer to the center.

Turning to the D-PAH\textsubscript{ali} signatures, the 4.65 and 4.75~\textmu m features are evident in most of the objects with a 4.35~\textmu m bump. Their relative intensities vary considerably from object-to-object, with the 4.65~\textmu m band dominating the 4.75~\textmu m feature at both positions in M17, the 4.75~\textmu m band slightly stronger in NGC1333-SVS3 and IRAS21282+5050-RIM-BKSUB, and both comparable in NGC2023-PDR and BD+303639-RIM. This behavior differs from that of the D-PAH\textsubscript{aro,4.35~\textmu m}/D-PAH\textsubscript{ali,4.65~\textmu m} ratio, with the two positions in M17 about seven times \emph{lower} than in the other objects, except for BD+303639-RIM. Considering what could drive these differences, one possibility is that they trace PAH D-processing and local conditions. For example, the low D-PAH\textsubscript{aro}/D-PAH\textsubscript{ali} ratio at both M17 positions may be associated with PAH destruction at the H~\textsc{ii}-region-PDR interface. Turning to the 4.65 and 4.75~\textmu m D-PAH\textsubscript{ali} bands, if they are indeed D-PAH\textsubscript{ali} bands, one may track D at aliphatic sites that are part of the hexagonal network while the other tracks D attached to unique aliphatic PAH structural sites or side groups that are attached to the hexagonal skeleton, their ratio driven by preferential PAH destruction. Then again, in some of the targets there is uncertainty associated with the entanglement of these features with the pedestals that are formed from the blending of the ro-vibrational lines of CO (see Figure~\ref{fig:co}). Settlement of these discrepancies will require a level of 3D spectral-spatial modeling beyond what is presented here and would continue to push JWST observations to their limit.

\section{Summary and Conclusions}
\label{sec:conclusions}

This is the second paper in a series studying the NIRSpec $\sim$1--5.3~\textmu m observations from JWST program 1591 that targets seven objects along the low-mass stellar life cycle with PAH emission. Here, the focus has been on the 4.1--5.1~\textmu m region and emission signatures from D- and CN-PAHs.

Spectra are extracted using a circular ($r$=1\textquotedbl.5) aperture centered on the FOV as well as from spatial zones identified through cluster analysis. Employing detailed spectral modeling, the observations are decomposed into different components. Unfortunately, the spatial-spectral analysis reaches in many cases the limits of the NIRSpec observations due to significant drops in the SNR of the spectra, allowing only for a qualitative analysis.

Any signature of the D-PAH\textsubscript{aro} feature at the canonical 4.40~\textmu m position is largely negligible with a derived [D/H]\textsubscript{aro}$<$1\% in all cases. In a number of spectra the decomposition places the feature slightly red shifted beneath and part of an unrelated emission complex that is, at least, made up of two emission lines.

The appearance of the two D-PAH\textsubscript{ali} features at 4.65 and 4.75~\textmu m is inconsistent, with on occasion one appearing without the other and the prominence of one over the other varying. Pedestals formed from the blending of the R- and P-branch ro-vibrational lines of CO match these features, respectively. [D/H]\textsubscript{ali}, based solely on the 4.65~\textmu m feature, range from 1.2--25.2\% for the single-aperture extractions.

Taken together, this brings into question earlier assignments of both the aromatic and aliphatic D-PAH features. To settle this will require spatial-spectral modeling that takes into account the 3D organization of the different emission and absorption regions found along the LOS. Though, the revised bandwidth and 4.35~\textmu m central position for D-PAH\textsubscript{aro} determined using anharmonic computations help resolve some of these uncertainties (this work and \citealt{2026NatComm.........E}), providing some credence to the raised doubt regarding the earlier assignments.

These revisions resolve some of the inconsistencies and uncertainties surrounding the D-PAH\textsubscript{ali}/D-PAH\textsubscript{aro} ratio when compared to PAH\textsubscript{ali}/PAH\textsubscript{aro} and, consequently, D/H\textsubscript{aro} and D/H\textsubscript{ali}. The revised PAH\textsubscript{aro} feature peak position and profile shows congruity with the 4.35~\textmu m bump. Thereby, attributing the 4.35~\textmu m bump to D-PAHs results in [D/H]\textsubscript{aro} $\simeq$ 1.2--6.2\%, with most targets falling between 3--4\%.

The bandwidth and central position of the \ch{C+N} stretch also has been revised. The 4.5~\textmu m updated position is separate and resolvable from the D-PAH features \citep[][]{2026NatComm.........E}. For the PN NGC7027-EDGE a distinct, strong feature is observed at the revised position \citep{2026A&A......L....B}, with perhaps some small hint for a much weakened feature for the two targeted PPNe. Moreover, the match between the feature and CN-PAH profile for NGC7027-EDGE is striking. Translating this into a CN-PAH fraction for this target yields CN-PAH/PAH $\simeq$ 10\%. This is considerable, but can possibly be reconciled by the presence of elevated levels of CN near the NIRSpec FOV.

\begin{acknowledgments}

This work would not have been possible without T.J.L., who passed away during the development of this project. His guiding hand and expertise in computational chemistry as applied to astronomy and astrophysics will be deeply missed by this team and all in the community.\\

This project is based on observations with the NASA/ESA/CSA James Webb Space Telescope obtained from the MAST at the Space Telescope Science Institute, which is operated by the Association of Universities for Research in Astronomy, Inc., under NASA contract NAS5-03127. Support for US investigators in program GO-01591 was provided by NASA through a grant from the Space Telescope Science Institute, which is operated by the Association of Universities for Research in Astronomy, Inc., under NASA contract NAS 5-26555. C.B., L.J.A., V.J.E., J.D.B., R.C.F., A.M., and P.T. acknowledge support from the Internal Scientist Funding Model (ISFM) Laboratory Astrophysics Directed Work Package at NASA Ames (22-A22ISFM-0009). C.B is thankful for an appointment at NASA Ames Research Center through the San Jos{\'e} State University Research Foundation (80NSSC22M0107). L.J.A., J.D.B., and A.M. are thankful for an appointment at NASA Ames Research Center through the Bay Area Environmental Research Institute (80NSSC23M0028). C.B., V.J.E, and R.C.F. are grateful for support from NASA grants 80NSSC26K0745 and 80NSSC26K1236 and the Mississippi Center for Supercomputing Research. V.J.E thanks Chapman University for support. E.P. acknowledges the Natural Sciences and Engineering Research Council of Canada. Computer time from the Pleiades and Aiken clusters of the NASA Advanced Supercomputer (NAS) is gratefully acknowledged. Special thanks go to program coordinator W.J.~Skipper, NIRSpec reviewer K.~Namisha and the JWST Help Desk, notably T.~Keyes, for their technical support. We thank Valentin Le Gouellec for his helpful discussions on CO in emission. Lastly, we thank the anonymous referee for their comments and suggestions that improved the manuscript.

\end{acknowledgments}

\begin{contribution}

C.B., L.J.A., T.J.L., J.D.B., and P.T. were responsible for conceptualization. C.B. was responsible for data curation, formal analysis, investigation, methodology, project administration, validation, visualization, and writing; both the original draft and during review \& editing. V.J.E. and R.C.F. were responsible for conceptualization, data curation, formal analysis, investigation, methodology and validation of the DFT computation. L.J.A., J.D.B., V.J.E., A.M., P.T., R.C.F., and E.P were responsible for validation and writing; both the original draft as well as during review \& editing.

\end{contribution}

\vspace{5mm}
\facilities{JWST(NIRSpec)}

\software{Astropy \citep[][]{2013A&A...558A..33A, 2018AJ....156..123A}, scikit-learn \citep[][]{scikit-learn}, pybaselines \citep[][]{pybaselines}, Yellowbrick \citep[][]{yellowbrick}, JWST Calibration Pipeline \citep[][]{bushouse_howard_2022_7182148}}

\bibliography{aamnem99,bibliography}{}
\bibliographystyle{aasjournalv7.1}

\onecolumngrid
\appendix
\restartappendixnumbering

\section{CO Emission Model}
\label{app:CO}

The vibrational energy of a transition is given by\footnote{For example, \url{https://lampz.tugraz.at/~hadley/ss1/molecules/spectroscopic_constants.php}}:
\begin{equation}
    E_{\rm vib}(v) = \omega_{\rm e}(v+\frac{1}{2}) - \omega_{\rm e}x_{\rm e}(v+\frac{1}{2})^{2}\ [\text{cm}^{-1}],
\end{equation}
where $\omega_{\rm e}$ is the fundamental vibrational frequency and $\omega_{\rm e}x_{\rm e}$ the anharmonic correction.

In turn, the rotational energy is given by:
\begin{equation}
    E_{\rm rot}(J) = (B_{\rm e} - \alpha_{\rm e}(v+\frac{1}{2}))J(J+1) - D_{\rm e}(J(J+1))^{\rm 2}\ [\text{cm}^{-1}],
\end{equation}
where  $J$ is the rotational quantum number, $B_{\rm e}$ is the rotational constant in cm\textsuperscript{\textminus1},  $\alpha_{\rm e}$ is the rotational-vibrational coupling constant in cm\textsuperscript{\textminus1}, and $D_{\rm e}$ is the centrifugal distortion constant in cm\textsuperscript{\textminus1}.

The energy levels are at $E_{\rm lev}(v,J) = E_{\rm vib} + E_{\rm rot}$ [cm\textsuperscript{\textminus1}]. For an allowed transition $\Delta v = 1$ and $\Delta J\pm1$. Thus:

\begin{equation}
    \nu_{k} = E_{\rm lev}(v+1, J\pm1) - E_{\rm lev}(v, J)\ [\text{cm}^{\rm -1}],
\end{equation}
where $\nu_{k}$ is the frequency of an individual transition. Transitions where $\Delta J=+1$ form the R-branch and those where $\Delta J=-1$ the P-branch.  Subsequently, rotational band intensities scale as:
\begin{equation}
  I(J) \propto (2J+1) e^{\frac{-hcE_{\rm rot}}{kT}},
\end{equation}
where $h$ is Planck's constant in erg s, $c$ is the speed of light in cm s\textsuperscript{\textminus1}, $k$ is Boltzmann's constant in erg K\textsuperscript{\textminus1}, and $T$ is the temperature in K.

To ensure the energy density in the P- ($I_{\rm P}$) and R-branches ($I_{\rm R}$) are equal, their integrated area in a spectrum are scaled to be the same:

\begin{equation}
  \int I_{\rm P}(\nu_{k})\mathrm{d}\nu_{k}=\int I_{\rm R}(\nu_{k})\mathrm{d}\nu_{k}.
\end{equation}

\begin{figure}
    \centering
    \includegraphics[width=0.5\linewidth]{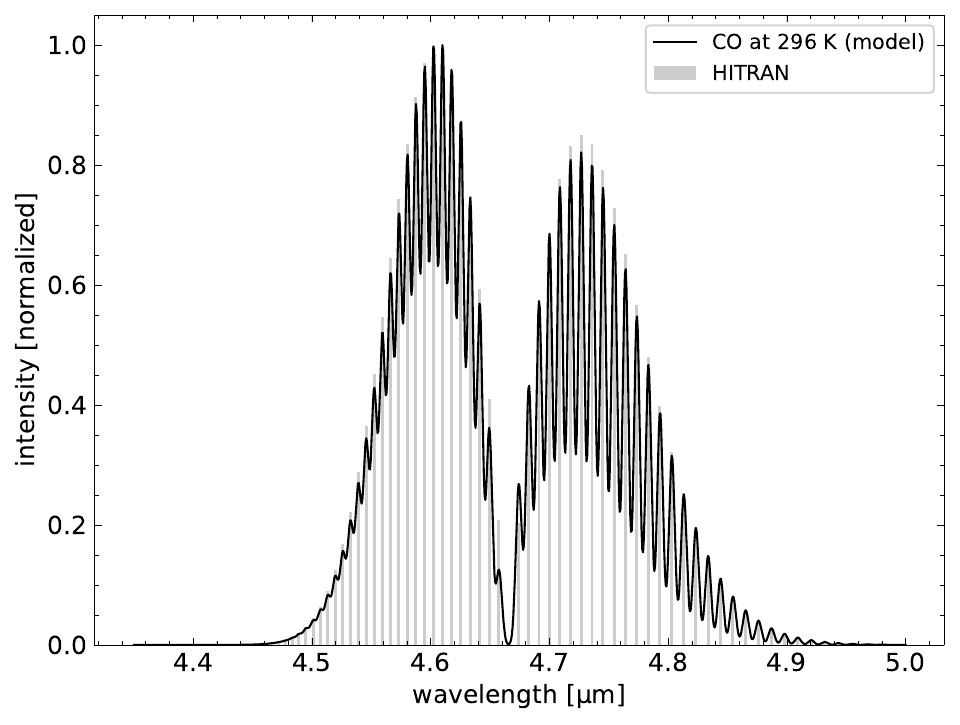}
    \caption{Modeled CO $v$=1-0 spectrum at 296~K compared to that from HITRAN.}
    \label{fig:co}
\end{figure}

Constants used for CO and \textsuperscript{13}CO are given in Table~\ref{tab:constants} and Figure~\ref{fig:co} compares this work's $v$=1-0 model against the 296~K HITRAN \citep[][]{2026JQSRT.35309807G} spectrum for CO \citep[][]{HITRAN-1077, HITRAN-1727}. The figure highlights the pedestals formed underneath the R- and P-branches from the overlap of the many individual $J$ lines.

\begin{deluxetable}{lDD}
    \tablecaption{Ro-vibrational Constants for CO and \textsuperscript{13}CO\label{tab:constants}}
    \tablehead{
     \colhead{constant} & \twocolhead{CO} & \twocolhead{\textsuperscript{13}CO}
    }
    \decimals
    \startdata
      $\omega_{\rm e}$          & 2169.81      & 2095.98 \\
      $\omega_{\rm e}x_{\rm e}$ & 13.29        & 0.0 \\
      $B_{\rm e}$               & 1.93128075   & 1.8379719 \\
      $\alpha_{\rm e}$          & 0.0175039    & 0.0 \\
      $D_{\rm e}$               & 0.0000061216 & 0.0000055 \\
    \enddata
    \tablecomments{Units in cm\textsuperscript{-1}.}
\end{deluxetable}

\section{Fitting}
\label{app:fitting}
\setcounter{figure}{0}
\setcounter{table}{0}

\begin{figure}
    \centering
    \includegraphics[width=0.75\textwidth]{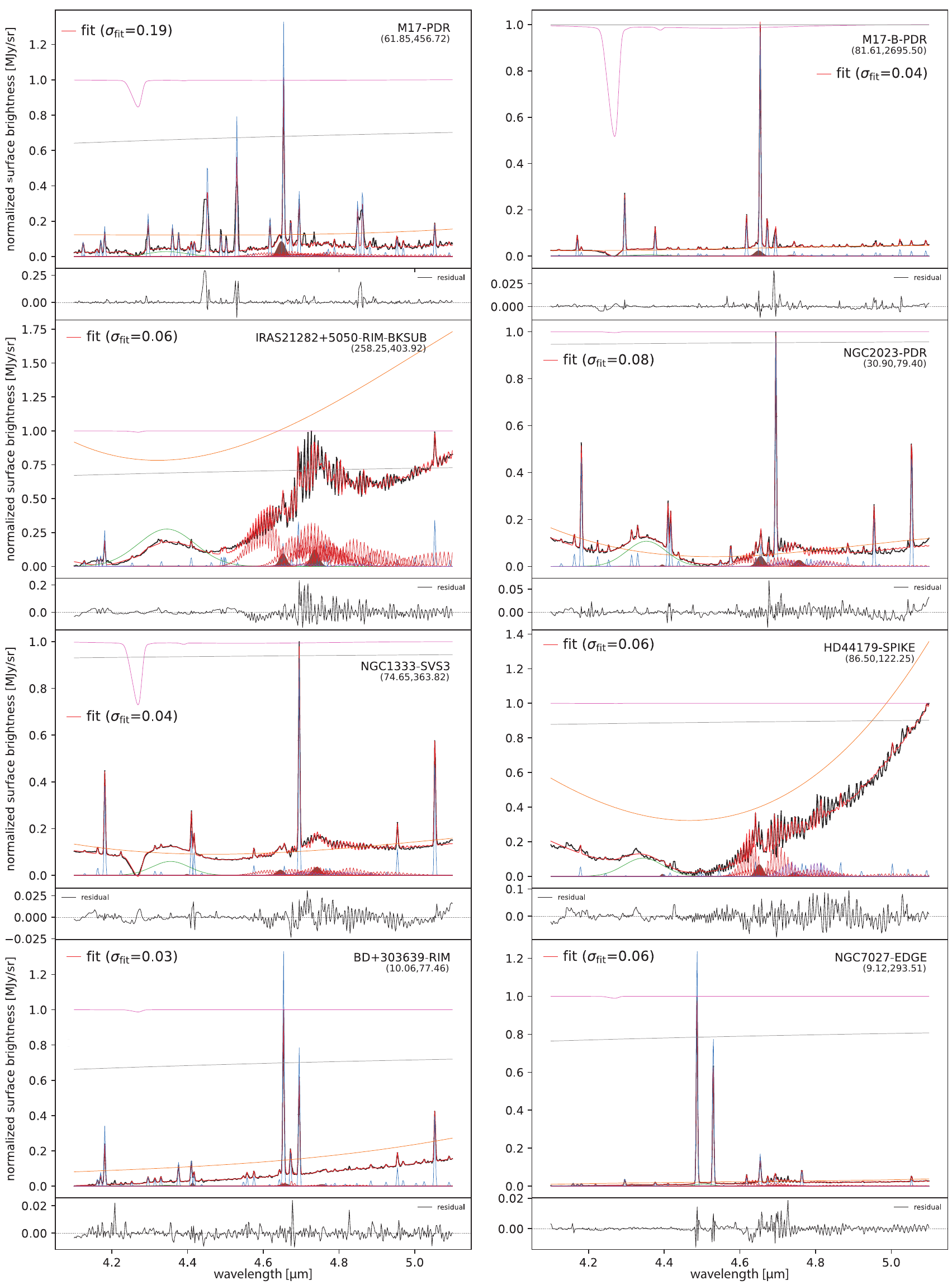}
    \caption{Details of the full-aperture spectral decomposition for each investigated target, presented such that the minimum and maximum surface brightness of the spectrum are at zero and one, respectively. The unaltered dynamic range is provided below the target name. In black the observations are shown, in red the total fit, in orange the continuum, in green the bump, in blue narrow emission lines, in maroon CO emission, in purple \textsuperscript{13}CO emission, and in brown the canonical D-PAH features. Attenuation by H\textsubscript{2}O+CO\textsubscript{2} ice and dust are shown in pink and grey, respectively, ranging from 0--1. Error bars have been indicated, but are typically smaller than the perceived line thickness.}
    \label{app:fig:fitting}
\end{figure}

Figure~\ref{app:fig:fitting} summarizes the details of the spectral decomposition for each of the investigated targets. Each spectrum is framed such that its minimum and maximum surface brightness are at zero and one, respectively. Figure~\ref{fig:stack_fit} provides a zoomed in view that clips the strongest emission lines. Table~\ref{tab:pah_features} presents the de-reddened (A\textsubscript{V} from Table~\ref{tab:fit}) intensities for the aromatic 3.3 and aliphatic 3.4~\textmu m bands. Tables~\ref{tab:gaussian_like} and \ref{tab:fit} present the derived parameters for the PAH-like features and those for the extinction, CO, and CO\textsubscript{2}, respectively. Despite the overall good fits with mismatches well below 10\%, some difficulties remain. These can be separated into those related to the modeling and those to the observations and their reduction.

\begin{deluxetable}{lDD}
\tablecaption{Full Aperture Analysis -- Main PAH Features \label{tab:pah_features}}
\tablehead{
  \colhead{target} & \twocolhead{I\textsubscript{3.3}} & \twocolhead{I\textsubscript{3.4}}
}
\decimals
\startdata
M17-PDR                   & 140.7(0.01)   & 21.6(0.2) \\
M17-B-PDR                 & 94.7($<$0.01) & 13.7(0.3) \\
NGC1333-SVS3              & 197.1(0.01)   & 24.3(0.6) \\
NGC2023-PDR               & 63.8($<$0.01) & 9.3(0.09) \\
IRAS21282+5050-RIM-BKSUB  & 433.7(0.05)   & 65.6(1.9) \\
HD44179-SPIKE             & 46.3($<$0.01) & 4.7(0.2)  \\
BD+303639-RIM             & 8.5($<$0.01)  & 1.0(0.04) \\
NGC7027-EDGE              & 14.1($<$0.01) & 2.0(0.1)  \\
\enddata
\tablecomments{Uncertainties are given in parenthesis. The uncertainty on A\textsubscript{V} and on the H\textsubscript{2}O+CO\textsubscript{2}-ice absorption have not been propagated during the de-reddening. Units in 10\textsuperscript{-21} W cm\textsuperscript{-2}.}
\end{deluxetable}

\begin{deluxetable}{lDDD}
\tablecaption{Full Aperture Analysis -- PAH-like Parameters \label{tab:gaussian_like}}
\tablehead{
  \colhead{feature} & \twocolhead{$\int I_{\nu}\mathrm{d}\nu$} & \twocolhead{$x_{0}$} & \twocolhead{FWHM} \\
  \colhead{} & \twocolhead{[10\textsuperscript{-21} W cm\textsuperscript{-2}]} & \twocolhead{[{\textmu}m]} & \twocolhead{[{\textmu}m]}
}
\decimals
\startdata
\hline
\multicolumn{7}{c}{M17-PDR} \\
\hline
bump & 3.8(0.3) & 4.3450(0.0001) & 0.1196(0.0003) \\
D-PAH\textsubscript{4.40} & - & - & - \\
D-PAH\textsubscript{4.65} & 2.0(0.2) & 4.6479(0.00002) & 0.0244(0.00004) \\
D-PAH\textsubscript{4.75} & 0.3(0.02) & 4.7405(0.0001) & 0.0255(0.0003) \\
\hline
\multicolumn{7}{c}{M17-B-PDR} \\
\hline
bump & 4.9(0.06) & 4.3550(0.00003) & 0.1060(0.00009) \\
D-PAH\textsubscript{4.40} & 0.2($<$0.01) & 4.4110(0.00005) & 0.0100(0.0001) \\
D-PAH\textsubscript{4.65} & 3.6(0.04) & 4.6495($<$0.00001) & 0.0236(0.00002) \\
D-PAH\textsubscript{4.75} & 0.8($<$0.01) & 4.7360(0.00003) & 0.0255(0.00006) \\
\hline
\multicolumn{7}{c}{NGC1333-SVS3} \\
\hline
bump & 5.6(0.3) & 4.3550(0.00006) & 0.1155(0.0002) \\
D-PAH\textsubscript{4.40} & 0.04(0.002) & 4.3984(0.0001) & 0.0099(0.0004) \\
D-PAH\textsubscript{4.65} & 0.4(0.02) & 4.6450(0.00007) & 0.0220(0.0002) \\
D-PAH\textsubscript{4.75} & 0.6(0.03) & 4.7417(0.00005) & 0.0255(0.0001) \\
\hline
\multicolumn{7}{c}{NGC2023-PDR} \\
\hline
bump & 1.8(0.10) & 4.3532(0.00008) & 0.1226(0.0002) \\
D-PAH\textsubscript{4.40} & 0.010(0.0007) & 4.3950(0.0002) & 0.0100(0.0005) \\
D-PAH\textsubscript{4.65} & 0.1($<$0.01) & 4.6544(0.00009) & 0.0244(0.0003) \\
D-PAH\textsubscript{4.75} & 0.08(0.004) & 4.7560(0.0002) & 0.0255(0.0004) \\
\hline
\multicolumn{7}{c}{IRAS21282+5050-RIM-BKSUB} \\
\hline
bump & 19.9(1.1) & 4.3450(0.00010) & 0.1766(0.0005) \\
D-PAH\textsubscript{4.40} & 0.01(0.007) & 4.4147(0.0036) & 0.0082(0.0050) \\
D-PAH\textsubscript{4.65} & 0.7(0.04) & 4.6520(0.00009) & 0.0220(0.0003) \\
D-PAH\textsubscript{4.75} & 1.1(0.06) & 4.7360(0.00008) & 0.0255(0.0002) \\
\hline
\multicolumn{7}{c}{HD44179-SPIKE} \\
\hline
bump & 1.3(0.4) & 4.3450(0.0003) & 0.1207(0.0009) \\
D-PAH\textsubscript{4.40} & 0.01(0.003) & 4.3952(0.0009) & 0.0082(0.0018) \\
D-PAH\textsubscript{4.65} & 0.1(0.04) & 4.6512(0.0002) & 0.0220(0.0006) \\
D-PAH\textsubscript{4.75} & 0.04(0.01) & 4.7442(0.0005) & 0.0209(0.0014) \\
\hline
\multicolumn{7}{c}{BD+303639-RIM} \\
\hline
bump & 0.08(0.07) & 4.3450(0.0014) & 0.0830(0.0036) \\
D-PAH\textsubscript{4.40} & 0.03(0.02) & 4.4132(0.0004) & 0.0082(0.0004) \\
D-PAH\textsubscript{4.65} & 0.06(0.05) & 4.6564(0.0004) & 0.0244(0.0012) \\
D-PAH\textsubscript{4.75} & 0.04(0.03) & 4.7552(0.0006) & 0.0240(0.0013) \\
\hline
\multicolumn{7}{c}{NGC7027-EDGE} \\
\hline
bump & 0.5(0.09) & 4.5050(0.0002) & 0.0566(0.0003) \\
D-PAH\textsubscript{4.40} & 0.007(0.001) & 4.4061(0.0013) & 0.0100(0.0017) \\
D-PAH\textsubscript{4.65} & - & - & - \\
D-PAH\textsubscript{4.75} & - & - & - \\
\enddata
\tablecomments{Uncertainties are given in parenthesis.}
\end{deluxetable}

\begin{deluxetable}{lDDD}
\tablecaption{Full-Aperture Analysis -- Extinction, CO and CO\textsubscript{2} Parameters \label{tab:fit}}
\tablehead{
  \colhead{target} & \twocolhead{A\textsubscript{V}} & \twocolhead{T\textsubscript{CO,$v$=1-0}} & \twocolhead{N$_{\rm CO_{2},10K}$} \\
  \colhead{} & \twocolhead{[mag]} & \twocolhead{[K]} & \twocolhead{[$\times10^{\rm 17}$~cm\textsuperscript{-2}]}
}
\decimals
\startdata
M17-PDR & 7.2(1.6) & 282.0(1.2) & 3.1($<$0.01) \\
M17-B-PDR & - & - & 12.2($<$0.01) \\
NGC1333-SVS3 & 1.2(1.0) & 233.0(1.3) & 5.8($<$0.01) \\
NGC2023-PDR & 0.9(1.0) & 139.0(0.9) & 0.07(0.005) \\
IRAS21282+5050-RIM-BKSUB & 6.4(1.0) & 298.0(0.5) & 0.2($<$0.01) \\
HD44179-SPIKE & 2.1(5.7) & 97.7(0.7) & 0.03(0.005) \\
BD+303639-RIM & 7.($>$10) & - & 0.2(0.02) \\
NGC7027-EDGE & 4.3(3.4) & 82.2(0.4) & 0.2(0.02) \\
\enddata
\tablecomments{Uncertainties are given in parenthesis.}
\end{deluxetable}

\onecolumngrid

\begin{figure}
    \centering
    \includegraphics[width=0.5\linewidth]{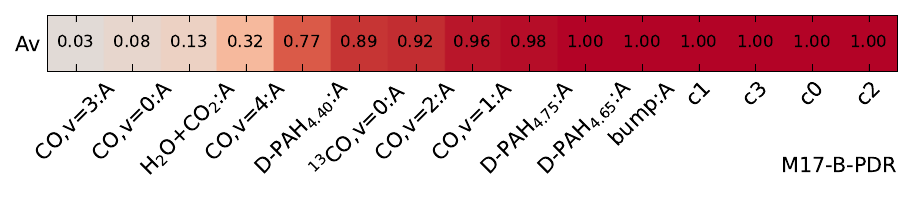}
    \caption{Correlation of the visual extinction A\textsubscript{V} with some of the main spectral components in the decomposition of the full-aperture extracted spectrum of M17-B-PDR. The coefficients of the Bernstein polynomial are indicated by c$x$.}
    \label{app:fig:correlation}
\end{figure}

On the modeling-side, the 3\textsuperscript{rd} order Bernstein polynomial likely oversimplifies the true shape of the (PAH) continuum \citep[][]{2026A&A...714A...4O}. In some cases clear evidence of an additional ice component arises as part of the blue wing of the CO\textsubscript{2} feature, and Gaussian band shapes are more than likely insufficient to fully capture the structure of the D-PAH emission \citep[e.g.,][]{2024A&A...685A..74P}. Moreover, the modeling is fraught with coupling, especially when it comes to extinction, which is illustrated in Figure~\ref{app:fig:correlation}. The decomposition can swing between no and significant extinction upon small changes, and sensitivity to initial parameter guesses is present. This is a recognized issue with spectral decompositions \citep[e.g.,][]{2018ApJ...858...67B}, and therefore the extinction is not well constrained, which is reflected in the uncertainties on A\textsubscript{V}. Furthermore, the aliphatic D-PAH features at 4.65 and 4.75~\textmu m are confused with the pedestals formed from the blending of the individual R- and P-branch rotational lines of CO, respectively (see Figure~\ref{fig:co}).

Focusing with more detail on a much smaller wavelength region compared to \citetalias{2023ApJ...959...74B} brings to light observational limitations as well as some new and remaining data reduction challenges. For example, uncertainties are likely underestimated, and M17-PDR exhibits some odd-looking blended line-like features. Specific to the full-aperture fits, the spectra sum up widely varying environments across a single, large circular aperture as well as along the LOS, which is an additional challenge for the spectral decomposition.\\

Next, the spectral decomposition for each of the full-aperture extracted spectra is discussed in turn.

\paragraph{M17-PDR}The 4.1--5.1~\textmu m spectrum at the PDR in M17 is more noisy than that at the B-PDR position (see Figure~\ref{fig:stack}). For the decomposition, it has the largest $\sigma_{\rm fit}$ at 19\%. This is ascribed to the unique, broad, strong line-like features at 4.45, 4.55, and 4.85~\textmu m that are data reduction artifacts. There are some signs that these are also present in the M17-PDR spectrum shown in \citetalias{2023ApJ...959...74B}, albeit less prominent because of how the spectra are presented there.

There is no evidence for an aromatic D-PAH feature at 4.40~\textmu m. However, both aliphatic features are recovered, with the one at 4.65~\textmu m about seven times more intense than that at 4.75~\textmu m. The determined deuterated aliphatic fraction is the second largest among the sample with [D/H]\textsubscript{ali} = 10.5\textpm5.0\%. The presence of the 4.35~\textmu m bump is perhaps at first glance not obvious, but is recovered by the decomposition.

Considerable extinction is found, with some confidence, at A\textsubscript{V} = 7.2\textpm1.6. Weak CO-emission at T\textsubscript{CO} = 282.0\textpm1.2~K is present, although difficult to discern by eye. Lastly, the shallow CO\textsubscript{2} ice feature implies a column density of N$_{\rm CO_{2}}$ = 3.1$\times$10\textsuperscript{17}~cm\textsuperscript{\textminus2} with an uncertainty $<$0.01$\times$10\textsuperscript{17}~cm\textsuperscript{\textminus2}.

\paragraph{M17-B-PDR}\citetalias{2023ApJ...959...74B} had a strong focus on this position in M17. Its spectrum appears not to be affected by the data reduction anomalies of the PDR position and $\sigma_{\rm fit}$ is far better at 4\%.

The deuterated fractions found are comparable to those reported in \citetalias{2023ApJ...959...74B}, namely [D/H]\textsubscript{aro} = 0.06\textpm0.16\% and [D/H]\textsubscript{ali} = 31\textpm12.7\% versus [D/H]\textsubscript{aro} = 0.22\textpm0.12\% and [D/H]\textsubscript{ali} = 25.2\textpm9.9\% here. In addition, the latter are more constrained. Both fractions are the largest across the sample. Compared to the 4.75~\textmu m D-PAH feature, the 4.65~\textmu m feature is almost five times more intense. Also here a bump at 4.35~\textmu m is not immediately evident but still recovered by the spectral decomposition.

Contrary to the PDR position, no extinction is apparent, whereas  \citetalias{2023ApJ...959...74B} reports a visual extinction, based on H~\textsc{i} recombination lines, of A\textsubscript{V} $\simeq$ 8 and matches that found here for the PDR position. This discrepancy is likely caused by the stratification of different spectral components along the line-of-sight (LOS), i.e., the broadband continuum and line emission are not co-spatial. Moreover, the narrow band (1~\textmu m) spectral decomposition may be insufficient to adequately constrain A\textsubscript{V} here and the coupling of extinction with other spectral components as alluded to could be in play as well.

No CO-emission is accounted for. However, the CO\textsubscript{2} ice absorption feature is considerably more pronounced than for the PDR position, with a derived column density of N$_{\rm CO_{2}}$ = 12.3$\times$10\textsuperscript{17}~cm\textsuperscript{\textminus2} at an uncertainty of $<$0.001$\times$10\textsuperscript{17}~cm\textsuperscript{\textminus2}. However, some absorption in the feature's blue wing remains unattributed, likely originating from an additional ice component. However, seeking an identification is beyond the scope of this paper. \citetalias{2023ApJ...959...74B} reported the column density N$_{\rm CO_{2}}$ = 10\textpm0.3$\times$10\textsuperscript{17}~cm\textsuperscript{\textminus2}. The slight discrepancy is attributed to defining a broad band instead of a local continuum and to including the 4.35~\textmu m PAH bump in the spectral decomposition.

\paragraph{NGC1333-SVS3}This is the first target presenting clear CO-emission (see Figure~\ref{fig:stack}). Despite the added complexity, the quality of the decomposition is good with $\sigma_{\rm fit}$ = 4\%.

There is some evidence for a weak aromatic D-PAH feature at 4.40~\textmu m and both aliphatic features are readily recovered. NGC1333-SVS3 is also the first target where the feature at 4.65~\textmu m is less intense, at almost two times, than its aliphatic counterpart at 4.75~\textmu m. Its determined aliphatic deuterated fraction is one of the lowest while its aromatic counterpart holds the third-lowest spot, with [D/H]\textsubscript{aro} = 0.02\textpm0.01 and [D/H]\textsubscript{ali} = 1.8\textpm0.9\%, respectively. The bump at 4.35~\textmu m is clearly recognized in the spectrum (see Figure~\ref{fig:stack}).

Some extinction is present with A\textsubscript{V} = 1.2\textpm1.0. The CO-emission is found at T\textsubscript{CO} = 233.0\textpm1.3~K, though the amplitude oscillations do not exactly follow the observations, especially at higher $v$-transitions. Lastly, the CO\textsubscript{2} ice absorption feature is well reproduced, giving a column density of N$_{\rm CO_{2}}$ = 5.8$\times$10\textsuperscript{17}~cm\textsuperscript{\textminus2} with an uncertainty of $<$0.01$\times$10\textsuperscript{17}~cm\textsuperscript{\textminus2}.

\paragraph{NGC2023-PDR}This is the first target \emph{without} clear CO\textsubscript{2} ice absorption (see Figure~\ref{fig:stack}). The spectral decomposition has, besides M17-PDR, the largest mismatch, but remains reasonable with $\sigma_{\rm fit}$ = 8\%.

Some evidence is present for a weak aromatic D-PAH feature at 4.40~\textmu m. Both aliphatic features are recovered with the one at 4.65~\textmu m about 25\% more intense. The inferred aromatic D fraction is among the lowest whereas its aliphatic counterpart is the lowest, with [D/H]\textsubscript{aro} = 0.02\textpm0.01 and [D/H]\textsubscript{ali} = 1.7\textpm0.9\%, respectively. At 4.35~\textmu m, the bump stands out in the spectrum (see Figure~\ref{fig:stack}).

Some, not well constrained, extinction with A\textsubscript{V} = 0.9\textpm1.0 is present. CO-emission is recovered at T\textsubscript{CO} = 139.0\textpm0.9~K, though again the amplitude oscillations do not exactly follow the observations. Absorption by CO\textsubscript{2} ice is negligible with a column density of N$_{\rm CO_{2}}$ = 7\textpm0.5$\times$10\textsuperscript{15}~cm\textsuperscript{\textminus2}.

\paragraph{IRAS21282+5050-RIM}\citetalias{2023ApJ...959...74B} performed their CO analysis on this target, albeit to a more limited extent. The spectral decomposition is considered good with $\sigma_{\rm fit}$ = 6\%.

There is some evidence for a weak aromatic D-PAH feature at 4.40~\textmu m, but it does not translate into a meaningful deuterated aromatic fraction because of the high intensity of the 3.3~\textmu m PAH band. The recovered aliphatic feature at 4.75~\textmu m is about 50\% more intense than its counterpart at 4.65~\textmu m. As for the aliphatic deuterated fraction, at [D/H]\textsubscript{ali} = 1.2\textpm0.4\% IRAS21282+5050-RIM has the lowest. The bump at 4.35~\textmu m is clearly discernible in the spectrum (see Figure~\ref{fig:stack}).

This target shows substantial, well constrained extinction with A\textsubscript{V} = 6.4\textpm1.0. The CO emission temperature T\textsubscript{CO} = 298.0\textpm0.5~K, which is considerably better constrained than that reported in \citetalias{2023ApJ...959...74B} but somewhat higher (T\textsubscript{CO} = 258\textpm17). This discrepancy is attributed to several factors, including the covered wavelength range being larger, taking a broad band continuum, and taking extinction into account. Nonetheless, the ringing pattern produced from the higher $v$-transitions is extremely well reproduced. Absorption by CO\textsubscript{2} ice is negligible with a column density of N$_{\rm CO_{2}}$ = 2$\times$10\textsuperscript{16}~cm\textsuperscript{\textminus2} at an uncertainty of $<$0.1$\times$10\textsuperscript{16}~cm\textsuperscript{\textminus2}.

\paragraph{HD44179-SPIKE}Unfortunately, the observations of this target are impacted by a diffraction spike caused by the secondary mirror strut aligning with the `spike' in the NIRSpec FOV \citepalias{2023ApJ...959...74B}. This could imply its spectrum is dominated by diffracted emission from the central region rather than the nebular regime. Nonetheless, the spectrum is analyzed as all others. Its decomposition is reasonable with $\sigma_{\rm fit}$ = 6\%, which is attributed to the interference likely negligibly impacting this relatively small wavelength region.

Some mild evidence is present for a weak aromatic D-PAH feature at 4.40~\textmu m. Both aliphatic features are recovered, with the one at 4.65~\textmu m more than twice as intense. The determined deuterated aromatic fraction is the third lowest in the sample with [D/H]\textsubscript{aro} = 0.03\textpm0.02\%. Its aliphatic counterpart sits at the median with [D/H]\textsubscript{ali} = 3.3\textpm2.0\%. At 4.35~\textmu m, the bump can be clearly discerned in the spectrum (see Figure~\ref{fig:stack}).

Moderately, but not well constrained, extinction is found with A\textsubscript{V} = 2.1\textpm5.7. Like IRAS21282+5050-RIM-BKSUB, the ringing pattern that originates from the interplay of P/Q-emission of different ro-vibrational levels of CO can be discerned. It is reasonably well reproduced with T\textsubscript{CO} = 97.7\textpm0.7~K. Lastly, absorption by CO\textsubscript{2} ice is negligible at a column density of N$_{\rm CO_{2}}$ = 3\textpm0.5$\times$10\textsuperscript{15}~cm\textsuperscript{\textminus2}.

\paragraph{BD+303639-RIM}This is the first target with a negligible 4.35~\textmu m bump (see Figure~\ref{fig:stack}). The spectral decomposition performs best on this target with $\sigma_{\rm fit}$ = 3\%. This is attributed to the relative simplicity of the spectrum.

There is only a weak sign of the aromatic D-PAH feature at 4.40~\textmu m. Nonetheless, given BD+303639-RIM's weak 3.3~\textmu m PAH band, this translates into the largest, but not well constrained, deuterated aromatic fraction at [D/H]\textsubscript{aro} = 0.43\textpm0.43\%. Both aliphatic features are more readily recovered, with the one at 4.65~\textmu m some 50\% more intense than that at 4.75~\textmu m. The determined deuterated aliphatic fraction is the third largest at [D/H]\textsubscript{ali} = 7.1\textpm6.4\%.

Considerable, but highly unreliable extinction is present with A\textsubscript{V} = 7 and an uncertainty $>$10. There is no true sign of CO-emission. Marginal CO\textsubscript{2} ice absorption is recovered with a column density of N$_{\rm CO_{2}}$ = 2\textpm0.2$\times$10\textsuperscript{16}~cm\textsuperscript{\textminus2}.

\paragraph{NGC7027-EDGE}This target is unique in having a distinct bump located at 4.5~\textmu m \citep[see Figure~\ref{fig:stack};][]{2026A&A......L....B}. For its spectral decomposition, the centroid of the `bump' component was therefore shifted from 4.35 to 4.5~\textmu m. The fit continues to perform well with $\sigma_{\rm fit}$ = 6\%. In addition, this is also the single target with negligible deuterated aliphatic PAH bands. Its relatively weak 3.3~\textmu m PAH band pushes the deuterated aromatic fraction towards some significance with [D/H]\textsubscript{aro} = 0.6\textpm0.03\%.

Moderate, but not well constrained extinction is found with A\textsubscript{V} = 4.7\textpm3.4. CO-emission is readily discerned in the spectrum and matched with T\textsubscript{CO} = 82\textpm0.4~K. Again, the amplitude oscillations fail to follow the observations. Absorption by CO\textsubscript{2} ice is marginal with a column density of N$_{\rm CO_{2}}$ = 2\textpm0.2$\times$10\textsuperscript{16}~cm\textsuperscript{\textminus2}.

\section{Clustering using Machine Learning}
\label{app:ML}
\setcounter{figure}{0}
\setcounter{table}{0}

\begin{figure*}
    \centering
    \includegraphics[width=\linewidth]{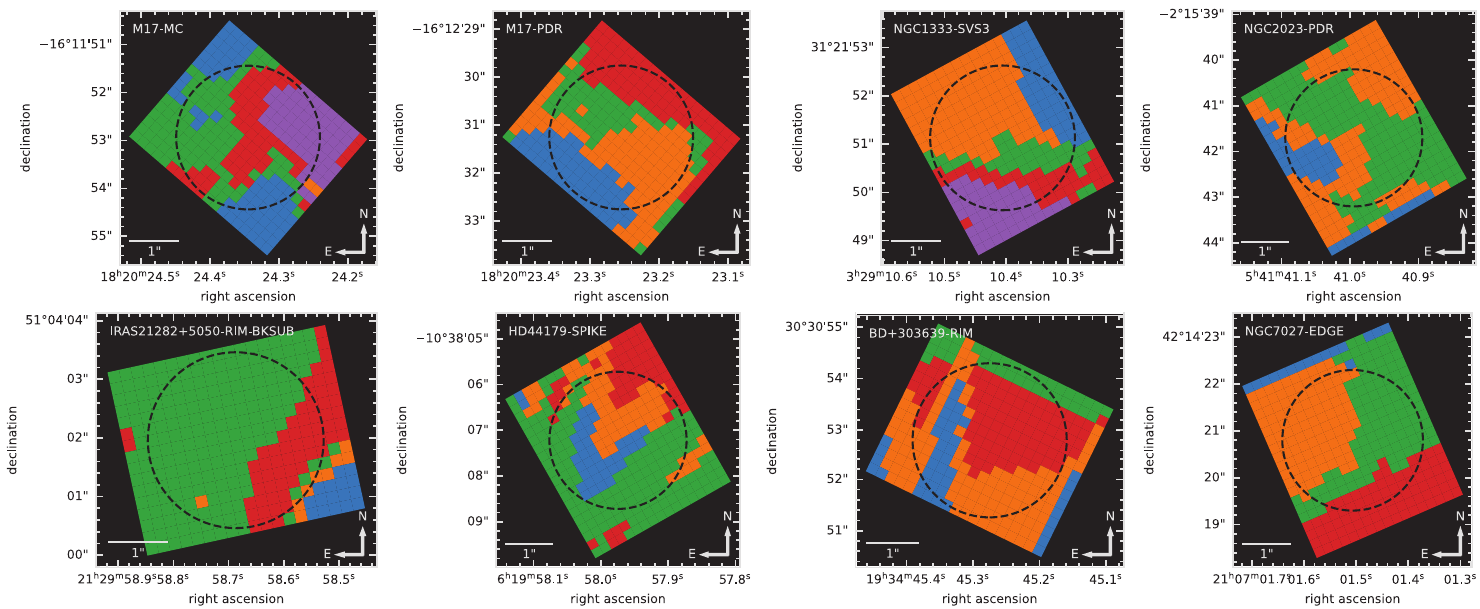}
    \caption{Clustering maps for each of the investigated targets. For reference, indicated are the circular ($r$=1\textquotedbl.5) apertures (black dashed) used for the full-aperture analysis.}
    \label{fig:clustering_maps}
\end{figure*}

Figures~\ref{fig:clustering_maps} and \ref{fig:clustering_fits} present the clustering maps and cluster spectra for each of the investigated targets, respectively. Tables~\ref{tab:clustering_pah_properties} and \ref{tab:clustering_non-pah_properties} do the same for the PAH-like parameters and those for the extinction, CO, and CO\textsubscript{2}, respectively.

\begin{figure*}
    \centering
   \includegraphics[width=0.35\textwidth]{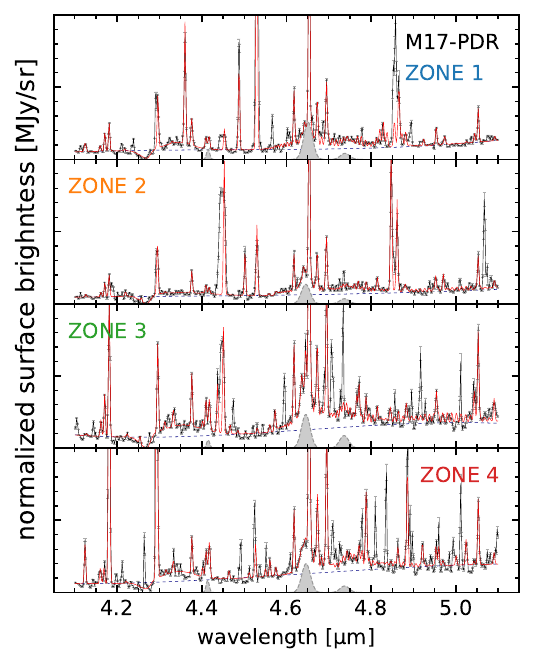}
   \includegraphics[width=0.35\textwidth]{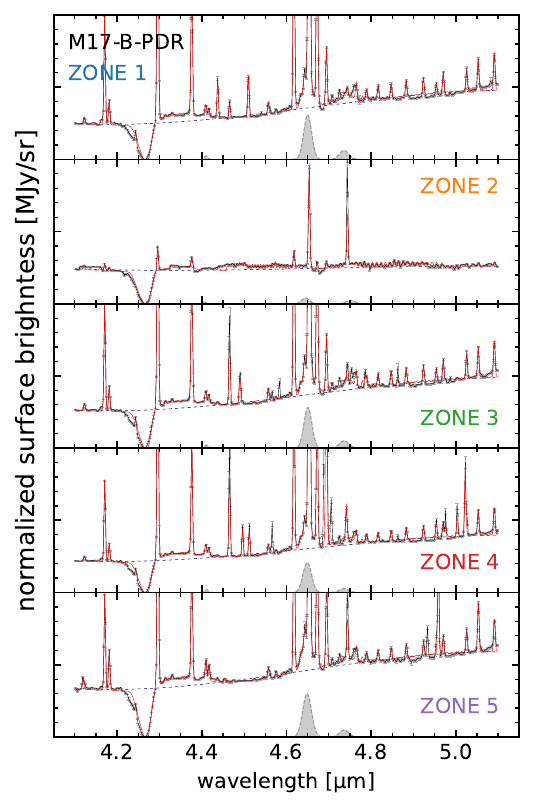}\\
   \includegraphics[width=0.35\textwidth]{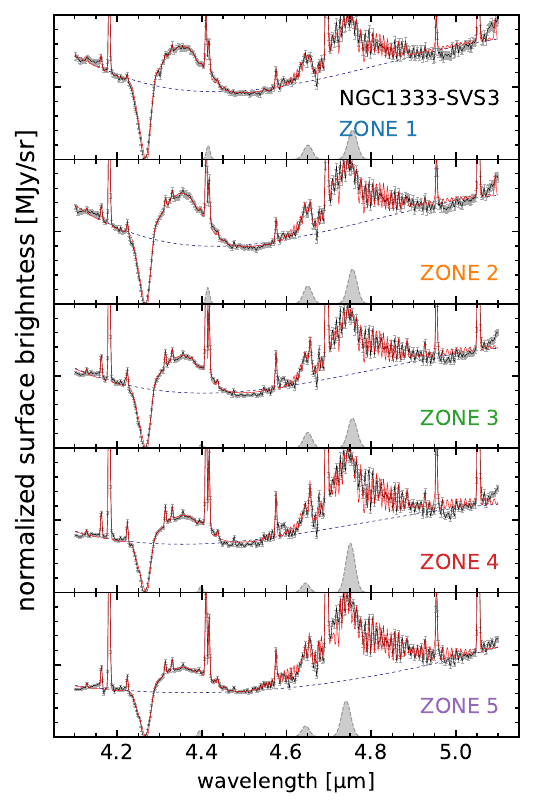}
   \includegraphics[width=0.35\textwidth]{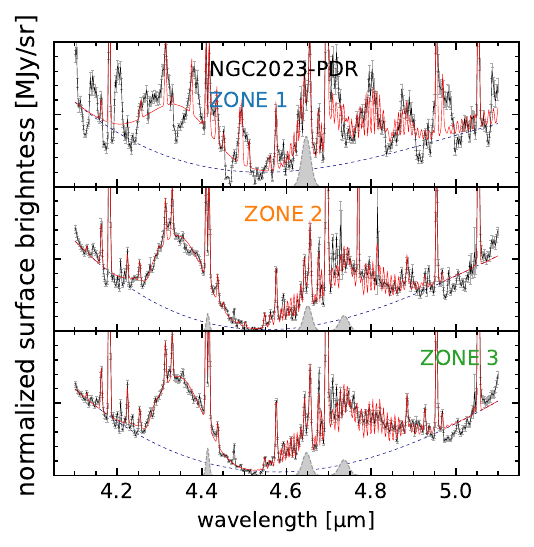}\\
   \caption{4.1--5.1~\textmu m spectrum for each of the zones identified through k-means clustering for the eight targets (black) fitted using a multi-component spectral model (red). The dashed line (blue) shows the extinction corrected broadband continuum. Error bars have been indicated. The components possibly attributable to D-PAHs (grey dashed lines) are also plotted. See Section~\ref{subsec:spatial} for details.}
   \label{fig:clustering_fits}
\end{figure*}

\begin{figure*}
   \ContinuedFloat
   \centering
   \includegraphics[width=0.35\textwidth]{IRAS21282+5050-RIM_clustering.pdf}
   \includegraphics[width=0.35\textwidth]{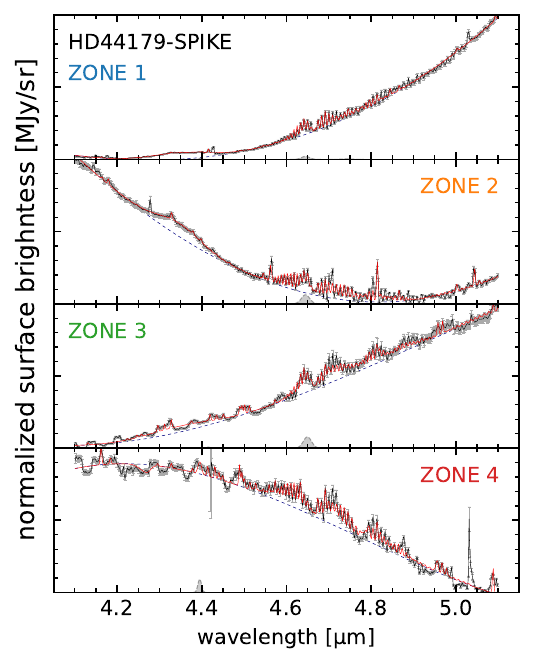}\\
   \includegraphics[width=0.35\textwidth]{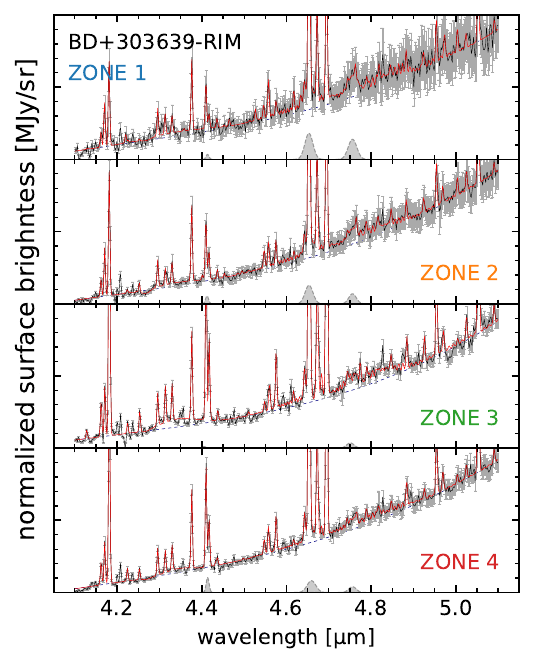}
   \includegraphics[width=0.35\textwidth]{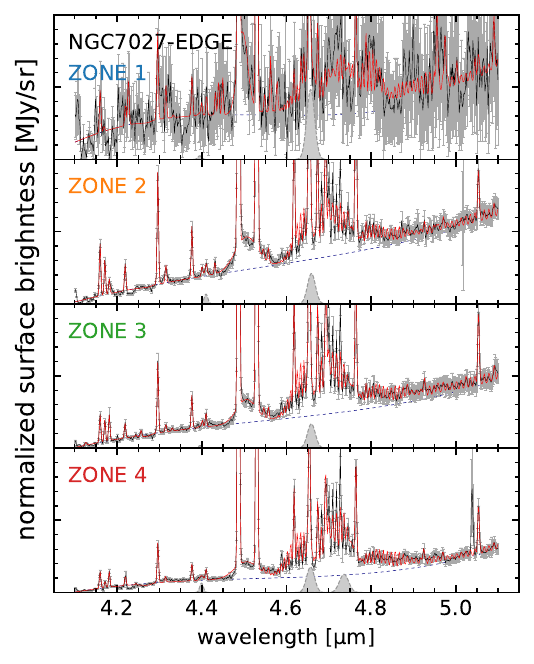}\\
   \caption{Continued from previous page.}
\end{figure*}

\begin{longrotatetable}
  \begin{deluxetable}{llllllllll}
    \tablecaption{Clustering Analysis -- PAH-like Parameters \label{tab:clustering_pah_properties}}
    \tablehead{
      \colhead{zone} & \colhead{I\textsubscript{3.3}} & \colhead{I\textsubscript{3.4}} & \colhead{I\textsubscript{4.40}} & \colhead{I\textsubscript{4.65}} & \colhead{I\textsubscript{4.75}} & \colhead{I\textsubscript{bump}} & \colhead{[D/H]\textsubscript{aro}} & \colhead{[D/H]\textsubscript{bump}} & \colhead{[D/H]\textsubscript{ali}} \\
    \colhead{\#} & \multicolumn{6}{c}{[10\textsuperscript{-21}~W cm\textsuperscript{\rm -2}]} & \multicolumn{3}{c}{[\%]}
    }
    \startdata
\multicolumn{10}{c}{M17-PDR} \\
\hline
1 & 71.8(0.2) & 9.7(2.9) & 0.1(0.03) & 1.0(0.05) & 0.2(0.03) & 1.6(0.07) & 0.19(0.11) & 2.7(1.4) & 11.5(6.2) \\
2 & 59.5(0.2) & 8.8(2.4) & 0.01(0.04) & 1.0(2.3) & 0.3(0.6) & 2.0(4.9) & 0.02(0.08) & 4.0(9.7) & 12.6(26.1) \\
3 & 35.6(0.10) & 5.5(2.3) & 0.05(0.08) & 0.5(0.7) & 0.2(0.3) & 1.2(1.8) & 0.17(0.28) & 4.1(6.2) & 10.4(14.4) \\
4 & 39.7(0.1) & 7.7(2.3) & 0.1(0.2) & 0.7($>$1) & 0.2(0.3) & 1.1(2.5) & 0.35(0.77) & 3.5(7.5) & 10($>$10) \\
\hline
\multicolumn{10}{c}{M17-B-PDR} \\
\hline
1 & 35.9(0.09) & 5.4(4.7) & 0.06(0.05) & 1.6(1.0) & 0.3(0.2) & 1.9(1.2) & 0.21(0.22) & 6.2(4.9) & 26.6(23.2) \\
2 & 1.2(0.01) & 0.2($>$1) & 0.01(0.004) & 0.07(0.01) & 0.05(0.007) & 0.6(0.07) & 1.25(0.76) & 37.4(12.6) & 33($>$100) \\
3 & 55.5(0.1) & 8.8(1.3) & 0.08(0.06) & 2.1(1.1) & 0.4(0.2) & 2.6(1.5) & 0.19(0.16) & 5.6(4.0) & 23.0(13.4) \\
4 & 37.4(0.07) & 5.8(1.2) & 0.06(0.04) & 1.4(0.7) & 0.2(0.1) & 1.9(1.0) & 0.19(0.16) & 5.9(4.3) & 22.8(13.5) \\
5 & 30.5(0.08) & - & 0.03(0.02) & 1.4(0.8) & 0.2(0.1) & 1.8(1.1) & 0.14(0.11) & 7.0(5.1) & - \\
\hline
\multicolumn{10}{c}{NGC1333-SVS3} \\
\hline
1 & 36.5(0.10) & 4.3(1.8) & 0.03(0.02) & 0.07(0.04) & 0.2(0.04) & 1.2(0.3) & 0.11(0.10) & 3.9(2.2) & 2.1(1.7) \\
2 & 113.6(0.3) & 11.9(5.0) & 0.09(0.05) & 0.2(0.09) & 0.4(0.1) & 3.7(0.9) & 0.10(0.08) & 3.9(2.1) & 2.3(1.7) \\
3 & 39.8(0.08) & 5.1(3.6) & - & 0.08(0.02) & 0.1(0.03) & 1.0(0.2) & - & 3.0(1.7) & 1.8(1.7) \\
4 & 76.3(0.2) & 10.9(6.3) & 0.02(0.03) & 0.06(0.07) & 0.4(0.4) & 1.5(1.9) & 0.03(0.05) & 2.4(3.2) & 0.7(1.0) \\
5 & 109.5(0.2) & 18.2(10.7) & 0.04(0.08) & 0.1(0.3) & 0.4(0.9) & 2.2(4.7) & 0.04(0.09) & 2.4(5.3) & 0.8($>$1) \\
\hline
\multicolumn{10}{c}{NGC2023-PDR} \\
\hline
1 & 10.7(0.05) & 1.4(3.2) & - & 0.04(0.06) & - & 0.4(0.6) & - & 4.6(6.7) & 4($>$10) \\
2 & 40.6(0.1) & 5.7(5.6) & 0.02(0.07) & 0.06($>$0.1) & 0.04($>$0.1) & 1.3(5.0) & 0.05($>$0.1) & 4($>$10) & 1.3(4.9) \\
3 & 55.8(0.2) & 8.8(3.1) & 0.03($>$0.1) & 0.06($>$0.1) & 0.05($>$0.1) & 1.5(6.3) & 0.07($>$0.1) & 3($>$10) & 0.9($>$1) \\
\hline
\multicolumn{10}{c}{IRAS21282+5050-RIM-BKSUB} \\
\hline
1 & 175.8(0.4) & 24.2(6.0) & 0.01($>$0.1) & - & 0.02($>$0.1) & 7($>$10) & - & 5($>$10) & - \\
2 & 107.5(0.2) & 15.0(4.9) & - & - & 0.06(0.04) & 3.5(1.0) & - & 3.9(2.3) & - \\
3 & 197.2(1.2) & 29.1(25.1) & 0.01(0.08) & - & 0.2(0.7) & 6($>$10) & - & 4($>$10) & - \\
4 & 371.1(0.7) & 57.5(19.7) & 0.04($>$0.1) & 0.2(0.3) & 1.0(0.9) & 15.1(14.8) & 0.01(0.04) & 4.9(5.1) & 0.5(0.6) \\
\hline
\multicolumn{10}{c}{HD44179-SPIKE} \\
\hline
1 & 15.6(0.06) & 1.5(1.1) & - & 0.03($>$0.1) & - & 0.6($>$1) & 0.02($>$0.1) & 4($>$10) & 2($>$10) \\
2 & 14.7(0.09) & 1.3(2.0) & - & 0.05($>$0.1) & - & 0.5($>$1) & - & 4($>$10) & 4($>$10) \\
3 & 51.1(0.4) & 5.8(8.9) & 0.02(0.09) & 0.4($>$1) & - & 2.3(8.1) & 0.04($>$0.1) & 5($>$10) & 8($>$10) \\
4 & 11.9(0.10) & 1.0(7.0) & 0.06($>$0.1) & - & - & - & 0.6($>$1) & - & - \\
\hline
\multicolumn{10}{c}{BD+303639-RIM} \\
\hline
1 & 1.1(0.04) & 0.1(0.5) & - & 0.02($>$0.1) & 0.02($>$0.1) & 0.04($>$0.1) & 0.2($>$1) & 4($>$10) & 17($>$100) \\
2 & 3.0(0.07) & 0.3(0.7) & - & 0.04($>$0.1) & 0.02($>$0.1) & 0.05($>$0.1) & 0.3($>$1) & 2($>$10) & 13($>$100) \\
3 & 5.1(0.05) & 0.6(0.7) & - & - & - & 0.09($>$0.1) & 0.03($>$0.1) & 2($>$10) & - \\
4 & 4.5(0.07) & 0.5(0.7) & 0.02($>$0.1) & 0.04($>$0.1) & 0.02($>$0.1) & 0.05($>$0.1) & 0.5($>$1) & 1($>$10) & 8($>$10) \\
\hline
\multicolumn{10}{c}{NGC7027-EDGE\textsuperscript{\dag}} \\
\hline
1 & 0.8(0.05) & 0.2(0.5) & - & 0.02($>$0.1) & - & 0.06($>$0.1) & 0.1($>$1) & - & 16($>$100) \\
2 & 13.3(0.1) & 1.8(8.2) & 0.01($>$0.1) & 0.09($>$0.1) & - & 0.5($>$1) & 0.1($>$1) & - & 6($>$10) \\
3 & 10.6(0.1) & 1.4(3.3) & - & 0.08($>$0.1) & - & 0.3($>$1) & 0.05($>$0.1) & - & 7($>$10) \\
4 & 27.0(0.2) & 4.2(8.3) & 0.03($>$0.1) & 0.2(0.8) & 0.1(0.6) & 0.7($>$1) & 0.15(0.75) & - & 5($>$10) \\
    \enddata
   \tablenotetext{\dag}{No calculated [D/H]\textsubscript{bump}}.
   \tablecomments{Uncertainties are given in parenthesis. Those on the deuterated fractions are predominantly driven by variations in the ratio of integrated cross sections and the blackbody intensity ratio. See also Section~\ref{sec:single}.}
    \end{deluxetable}
\end{longrotatetable}

\onecolumngrid

\begin{deluxetable}{llll}
  \tabletypesize{\footnotesize}
  \tablecaption{Clustering Analysis -- Extinction, CO, and CO\textsubscript{2} Parameters \label{tab:clustering_non-pah_properties}}
  \tablehead{
    \colhead{zone} & \colhead{A\textsubscript{V}} & \colhead{T\textsubscript{CO,$v$=1-0}} & \colhead{N$_{\rm CO_{2},10K}$} \\
    \colhead{\#} & \colhead{[mag]} & \colhead{[K]} & \colhead{[$\times10^{\rm 17}$ cm\textsuperscript{\rm -2}]}
  }
  \startdata
\multicolumn{4}{c}{M17-PDR} \\
\hline
1 & 12.0(0.5) & 210.0(14.6) & 3.2(0.1) \\
2 & 4($>$10) & 10.0(4.4) & 3.5(0.2) \\
3 & 3($>$10) & 10($>$10) & 2.7(0.2) \\
4 & 2($>$10) & 10.0(1.9) & 1.9(0.2) \\
\hline
\multicolumn{4}{c}{M17-B-PDR} \\
\hline
1 & 0.8($>$1) & 15.9(2.7) & 11.6(0.08) \\
2 & 6.8(1.9) & 1890.0(72.8) & 30.1(0.08) \\
3 & - & 15.7(1.7) & 11.9(0.06) \\
4 & 0.2($>$1) & 16.4(3.2) & 12.4(0.07) \\
5 & - & 10.0(2.5) & 13.8(0.07) \\
\hline
\multicolumn{4}{c}{NGC1333-SVS3} \\
\hline
1 & 0.09($>$0.1) & 85.9(15.3) & 6.0(0.2) \\
2 & 0.9($>$1) & 93.9(19.5) & 5.4(0.2) \\
3 & 0.08($>$0.1) & 75.3(8.6) & 5.9(0.1) \\
4 & 5($>$10) & 105.0(10.6) & 5.8(0.2) \\
5 & 3($>$10) & 314.0(42.9) & 6.1(0.2) \\
\hline
\multicolumn{4}{c}{NGC2023-PDR} \\
\hline
1 & 0.6($>$1) & 88.7(26.0) & - \\
2 & - & 190.0(61.4) & 0.4(0.2) \\
3 & 0.8($>$1) & 200.0(54.4) & 0.5(0.2) \\
\hline
\multicolumn{4}{c}{IRAS21282+5050-RIM-BKSUB} \\
\hline
1 & - & 76.3(31.0) & - \\
2 & 0.3($>$1) & 74.6(17.9) & - \\
3 & 6($>$10) & 187.0(22.9) & - \\
4 & 5($>$10) & 323.0(13.7) & 0.2(0.07) \\
\hline
\multicolumn{4}{c}{HD44179-SPIKE} \\
\hline
1 & 1($>$10) & 62.8(9.1) & - \\
2 & 3($>$10) & 205.0(66.4) & - \\
3 & 4($>$10) & 78.2(16.2) & - \\
4 & 1($>$10) & 178.0(37.5) & 0.4(0.1) \\
\hline
\multicolumn{4}{c}{BD+303639-RIM} \\
\hline
1 & - & 473($>$1000) & 0.3($>$1) \\
2 & - & 450($>$1000) & 0.5($>$1) \\
3 & 4($>$10) & 10.0(4.2) & 0.2(0.5) \\
4 & 4($>$10) & 10.0(8.5) & 0.2(0.5) \\
\hline
\multicolumn{4}{c}{NGC7027-EDGE} \\
\hline
1 & 7($>$10) & 79.1(93.2) & 0.4($>$1) \\
2 & 10($>$10) & 69.1(15.8) & 0.2(0.6) \\
3 & 8($>$10) & 82.9(14.6) & 0.4(0.7) \\
4 & 12.0(83.9) & 117.0(13.8) & 0.6(0.7) \\
  \enddata
  \tablecomments{Uncertainties are given in parenthesis.}
\end{deluxetable}

\onecolumngrid

Next, the results of the spatial-spectral decomposition for each of the targets is discussed in turn.

\paragraph{M17-PDR}The four zones that were identified are, in broad strokes, spatially organized parallel to the north-western edge of the FOV. Spectroscopically, there is little variation in the 4.1--5.1~\textmu m region. Zones 3 and 4 are far richer in line emission than zones 1 and 2. The anomalous line-like emission at 4.25 and 4.85~\textmu m show some evolution between the zones, with the former only really an issue in zones 2 and 3, and the latter in zone 1. This seems to indicate multiple, discrete lines are involved.

By eye, there is some evidence for an aromatic D-PAH feature around 4.40~\textmu m for zones 1, 3, and 4. Only zone 1 displays this feature with any confidence (SNR$>$3), translating in [D/H]\textsubscript{aro,1} = 0.19\textpm0.11\%. Moreover, its peak position appears red shifted from the canonical 4.40~\textmu m position to coincide with a feature composed of at least two lines.

The aliphatic features at 4.65 and 4.75~\textmu m are clearly present in all zones, with the former consistently more intense that the latter. Nonetheless, the feature is detected only for zone 1 with any confidence, translating in [D/H]\textsubscript{ali,1} = 11.5\textpm6.2\%. In all cases, like with the full-aperture extraction, no 4.35~\textmu m bump is obviously present but is still recovered by the decomposition.

Considerable to moderate extinction with A\textsubscript{V} ranging from 12--3 is found. Though again, only for zone 1 is it meaningful with an uncertainty of 0.5.

For zone 1, CO-emission at T\textsubscript{CO,1} = 210.0\textpm14.6~K is present, although at no noticeable intensity. For the remaining zones the temperature is pegged at the lower limit of 10~K and the CO-emission also lacks in intensity. Most likely, the CO component in the model is able to accommodate some of the noise in the spectra.

In the spectra of all four zones the weak CO\textsubscript{2} ice feature is readily, with good confidence, recovered by the decomposition. Its column density ranges from N$_{\rm CO_{2}}$ = 3.5--1.9$\times$10\textsuperscript{17}~cm\textsuperscript{\textminus2}, with an associated uncertainty $\sim$0.2$\times$10\textsuperscript{17}~cm\textsuperscript{\textminus2}.

\paragraph{M17-B-PDR}The five zones identified lack a clear, distinct spatial organization. The two spatially separated sections encompassing the northern and southern corners of the FOV that make up zone 1 are notable. At first glance, little spectral variation appears between the zones, except for zone 2. Notably, the spectrum of zone 2 is free of most of the emission lines seen for the other zones and comprises only two spatial pixels. Inspection of its average $\sim$1--5.3~\textmu m spectrum reveals a strong 3~\textmu m water absorption band. Likely, zone 2 covers a thoroughly embedded object at the edge of the FOV.

There is very weak evidence for a feature around 4.40~\textmu m. Like for M17-PDR, its peak position is red shifted from the canonical position and overlaps with another multi-component spectral feature. Though extremely weak, a reliable aromatic fraction of [D/H]\textsubscript{aro,2} = 1.25\textpm0.76\% can only be derived for zone 2.

The aliphatic features at 4.65 and 4.75~\textmu m are, mostly reliable, present in all zones, with the first in all cases more intense than the second. Though, for zone 2 their intensity is considerably weaker. Only for zones 1, 3, and 4 can [D/H]\textsubscript{ali} be readily determined.  As for zone 2, the 3.4~\textmu m intensity has a large associated uncertainty that is attributed to the presence of the strong water absorption feature at 3~\textmu m, and for zone 5 the decomposition produces insufficient signal in the feature. Then, [D/H]\textsubscript{ali} ranges from 22.8--26.6\% with zones 3 and 4 more reliable. As before, in all cases no obvious 4.35~\textmu m bump is present but is recovered by the decomposition. Also here the retrieved intensity is much weaker for zone 2.

Zone 2 has the only spectrum affected by considerable, reliable extinction with A\textsubscript{V,2} = 6.8\textpm1.9. Low temperature, low intensity CO-emission is observed for all but zone 2. As with M17-PDR, it likely is able to accommodate some of the noise in the spectra. For zone 2, the CO-emission temperature is very high at T\textsubscript{CO,2} = 1890.0\textpm72.0~K, but the component still possesses low intensity. Nonetheless, compared to the other zones, the CO emission cleanly matches up with part of the spectral substructure seen.

For all five zones the strong CO\textsubscript{2} ice absorption feature is readily, with good confidence, reproduced. Only zone 2 has the additional absorption feature potentially embedded in its red wing. The derived column density for zones 1 and 3--5 is comparable, with N$_{\rm CO_{2}}$ = 11.6--13.8$\times$\textsuperscript{17}~cm\textsuperscript{\textminus2} and an associated uncertainty $\sim$0.07$\times$10\textsuperscript{17}~cm\textsuperscript{\textminus2}. For zone 2 the derived column density is much higher at N$_{\rm CO_{2},2}$ = 30.1\textpm0.08$\times$\textsuperscript{17}~cm\textsuperscript{\textminus2}.

\paragraph{NGC1333-SVS3}The five zones identified are largely organized in a south to north progression with the largest, northern-most region made up of two zones paralleling the edge of the FOV. Little-to-no spectral variation is observed between the zones,

Zones 1 and 2 present a relatively strong feature around 4.40~\textmu m. As with the previous two targets, the peak position is red shifted from the canonical position and overlaps with another complex of features. Contrary, for zones 3--5 the feature appears weak and peaks closer to the canonical position. This is despite the same spectral complex being present. However, the scale in Figure~\ref{fig:clustering_model} can be somewhat misleading as the intensity in zone 5 is actually stronger than in zone 1, albeit not very reliably. Only zones 1 and 2 provide a somewhat reliable aromatic deuterated fraction of [D/H]\textsubscript{aro,1} = 0.11\textpm0.10\% and [D/H]\textsubscript{aro,2} = 0.10\textpm0.08\%, respectively.

The aliphatic features at 4.65 and 4.75~\textmu m are present in all zones, with the latter, like in the full-aperture spectrum, consistently more intense than the former. For all but zones 4 and 5, [D/H]\textsubscript{ali} can be determined with some reliability, ranging from 1.8--2.3\% and an associated uncertainty of 1.7\%. At 4.35~\textmu m, the bump is readily identified for all the zones.

Extinction shows considerable variation ranging from
A\textsubscript{V} = 0.09--5 between the zones, though none is reliable. Emission from CO is clearly present in all the spectra and reasonably well reproduced in the decompositions, albeit unable to match the higher order ringing in detail. T\textsubscript{CO} ranges from $\sim$75--314~K and is overall well constrained.

The strong CO\textsubscript{2} ice absorption feature is readily and reliably reproduced for all five zones. Derived column densities are very comparable, ranging from N$_{\rm CO_{2}}$ = 5.4--6.1$\times$10\textsuperscript{17}~cm\textsuperscript{\textminus2} with an associated uncertainty of $\sim$0.2$\times$10\textsuperscript{17}~cm\textsuperscript{\textminus2}.

\paragraph{NGC2023-PDR}Only three zones are identified, where zone 2 is made up of two spatially separated regions, basically cut in half by zone 3. Zone 1 is largely surrounded by zone 2, at least up to the edge of the FOV. The spectra of zones 2 and 3 show very little variation while that of zone 1 is peculiar. All spectra are relatively low in SNR, but that of zone 2 appears to be all noise. This is despite it being composed of the average spectra of 41 spatial pixels.

Zones 2 and 3 show a somewhat prominent red shifted feature around 4.40~\textmu m that coincides with another, readily identified, emission component. Given the relatively low SNR, none of the D-PAH features is detected with any confidence. Thereby, neither of the D fractions can be determined with any reliability. While clearly distinguishable, the 4.35~\textmu m similarly suffers from a lack in SNR and its derived intensity is highly uncertain.

Extinction varies from none to very little, albeit highly uncertain. CO emission is identifiable in the spectra of zones 1 and 2 and somewhat reasonably reproduced. Though, it is unable to match the higher order ringing in detail. T\textsubscript{CO} is well constrained and ranges from $\sim$90--200~K. Similarly, the recovered, weak CO\textsubscript{2} ice absorption is somewhat reliably constrained between N$_{\rm CO_{2}}$ = 4--5$\times$10\textsuperscript{16}~cm\textsuperscript{\textminus2} for zones 1 and 2 with an associated uncertainty of 0.2$\times$10\textsuperscript{16}~cm\textsuperscript{\textminus2}.

\paragraph{IRAS21282+5050-RIM-BKSUB}The four identified zones form what appears to be concentric circles emanating from center of the nebula. Zone 4 is almost entirely embedded in zone 3, which could point to a detached shell. However, their spectral similarity argues against that. Moving from zone 1 to 2 to 3 is accompanied by significant spectral changes. Zone 1 is dominated by a relatively simple continuum that becomes more complex when moving to zones 2 and 3, where the 4.35~\textmu m bump becomes increasingly more prominent as well as the emission from CO.

Any clear signs of a feature around 4.40~\textmu m are absent. For zone 3 the sole aliphatic D-PAH feature at 4.75~\textmu m can be discerned, but a direct attribution cannot be made confidently. Both the aliphatic D-PAH feature at 4.65 and 4.75~\textmu m are present in zone 4, the latter stronger than the former, but they come with little certainty.

Extinction varies from none to moderate, albeit not very well constrained. CO emission is identified in the spectra of all zones and is very well reproduced, matching the higher order ringing in detail. The associated excitation temperatures are well constrained, with T\textsubscript{CO} ranging from $\sim$75--323~K. For all but zone 4 some very weak CO\textsubscript{2} ice absorption is recovered, which is reasonably well constrained with N$_{\rm CO_{2},3}$ = 2\textpm0.7$\times$10\textsuperscript{16}~cm\textsuperscript{\textminus2}.

\paragraph{HD44179-SPIKE}The four zones identified clearly mimic a `spike'-like structure that matches that observed in Hubble Space Telescope imagery \citepalias[see e.g.,][Figure~5]{2023ApJ...959...74B}. There appears to be a spatial evolution along the axis of the `spike' from zone 4 to 2 to 1, where the structure itself is embedded in zone 3. The spectra show a peculiar evolution where that of zone 1 and 3 are both rising and that of zone 2 and 4 declining. All four spectra seem impeded by a somewhat low SNR. As noted earlier, unfortunately this particular source suffered from observational anomalies, making it largely unreliable \citepalias[][]{2023ApJ...959...74B}. Though, clearly the full-aperture extraction is less impacted, possibly the larger aperture cancels out some of the effects of the overlapping diffraction spike.

This unreliability is reflected in all parameters and their associated uncertainties derived from the spectral decomposition. Only the CO emission is somewhat well constrained, and for zone 4 the CO\textsubscript{2} ice absorption is as well. The CO emission matches reasonably well, even reproducing some of the ringing from the higher levels. T\textsubscript{CO} ranges from $\sim$63--205~K and N$_{\rm CO_{2},4}$ = 4\textpm1$\times$10\textsuperscript{16}~cm\textsuperscript{\textminus2}.

\paragraph{BD+303639-RIM}The four zones identified are mostly organized parallel the northern boundary of the FOV with zone 1 a narrow filament cutting in from the southern edge of the FOV. Little variation is observed between the spectra of each zone. The spectra appear extremely deficient in SNR. As expected, this is reflected in the uncertainty in the parameters derived from the spectral decomposition. That is, no parameter is constrained.

Purely qualitative, there is some indication for the presence of a red shifted aromatic D-PAH feature around 4.40~\textmu m that overlaps with an already present emission structure. Both aliphatic D-PAH features show up at 4.65 and 4.75~\textmu m for zones 1--4, but only the latter for zone 3. Where both are present, the 4.65~\textmu m feature is strongest. A bump at 4.35~\textmu m is somewhat discernible in the spectra and fiducially identified by the decomposition.

Any emission from CO has low intensity, is unconstrained, and likely serves to match noise. The same holds for the found CO\textsubscript{2} ice absorption.

\paragraph{NGC7027-EDGE}The four zones identified are mainly organized in a north-south arrangement where they lay parallel the southern edge of the FOV and zone 1 and 3 split the large center region into two, about equally, perpendicularly. Little spectral variation is observed for zones 2--4. However, that of zone 1, which averages the spectra of 16 spatial pixels, is clearly noise-dominated. In all, the SNR for all spectra appears deficient. As before, the low SNR is reflected in the derived parameters and their uncertainty, most not being constrained.

From purely a qualitative perspective, there is some indication of an aromatic D-PAH feature around 4.40~\textmu m, albeit red shifted and overlapping with another emission complex for zone 2. A 4.65~\textmu m aliphatic D-PAH feature is seen for all zones, with its 4.75~\textmu m counterpart only appearing for zone 4, where it is weaker. At 4.5~\textmu m, the novel bump \citep[][]{2026A&A......L....B} is easily discernible but, despite this, not well constrained.

Though very uncertain, considerable extinction is found. Much of the CO emission is lost in the noise. Nonetheless, T\textsubscript{CO} is reasonably constrained for zones 2--4, ranging from $\sim$70--117~K. Some unconstrained absorption from CO\textsubscript{2} ice is present, which is likely helping to match the noise.

\end{document}